%% file: main.tex
\pdfoutput=1
\documentclass[sigconf, nonacm]{acmart}
\usepackage{pvldb}
\renewcommand\vldbdoi{XX.XX/XXX.XX}
\renewcommand\vldbpages{XXX-XXX}
\renewcommand\vldbavailabilityurl{https://github.com/ducndh/sirius/tree/vldb2027-submission/vldb2027-artifact}

\makeatletter
\def\NAT@cmprs{\z@}
\makeatother

\usepackage{listings}
\usepackage{xcolor}
\usepackage{colortbl}
\usepackage{tcolorbox}
\usepackage{booktabs}
\usepackage{multirow}
\usepackage[shortlabels]{enumitem}
\usepackage{pifont}
\usepackage{tikz}
\usepackage{fontawesome5}
\usepackage{amsmath}
\usetikzlibrary{arrows.meta,positioning,fit,calc}
\usepackage{pgfplots}
\usepgfplotslibrary{groupplots}
\pgfplotsset{compat=1.18}
\input{plotstyle}
\tcbuselibrary{raster,skins}
\input{vector-join-style}


\newcommand{\sq}[1]{\textquotesingle#1\textquotesingle}
\newcommand{\rev}[1]{#1} %
\definecolor{cnmark}{HTML}{6A1B9A}

\theoremstyle{acmdefinition}

\newcommand{\rangejoin}{\mathbin{\bowtie_{\varepsilon}}}
\newcommand{\gkjoin}{\mathbin{\bowtie_{k}}}
\newcommand{\rkjoin}{\mathbin{\bowtie_{k}^{\forall}}}

\newcommand{\erkjoin}
{\mathbin{\overline{\bowtie}_{k}^{\forall}}}
\newcommand{\egkjoin}{\overline{\bowtie}_{k}}
\newcommand{\erangejoin}{\overline{\bowtie}_{\varepsilon}}

\newcommand{\agkjoin}{\mathbin{\widetilde{\bowtie}_{k}}}
\newcommand{\arkjoin}{\mathbin{\widetilde{\bowtie}_{k}^{\forall}}}
\newcommand{\arangejoin}{\mathbin{\widetilde{\bowtie}_{\varepsilon}}}

\AtBeginDocument{%
  }

\begin{document}

\fancyhead{} %
\fancyfoot{} %
\fancyfoot[C]{\thepage} %

\title{Vector Joins in a GPU SQL Engine} %

\author{Dinh Huu Duc Nguyen}
\email{dnguyen56@wisc.edu}
\affiliation{%
  \institution{University of Wisconsin-Madison}
  \city{Madison}
  \country{USA}
}

\author{Yayen Lin}
\email{yayen@cs.wisc.edu}
\affiliation{%
  \institution{University of Wisconsin-Madison}
  \city{Madison}
  \country{USA}
}

\author{Corey Nolet}
\email{cnolet@nvidia.com}
\affiliation{%
  \institution{NVIDIA}
  \city{Maryland}
  \country{USA}
}

\author{Xiangyao Yu}
\email{yxy@cs.wisc.edu}
\affiliation{%
  \institution{University of Wisconsin-Madison \& NVIDIA}
  \city{Madison}
  \country{USA}
}

\begin{abstract}
Vectors are becoming a standard data type in databases. 
\rev{While database engines typically serve vector search as a lookup of one query vector or a small batch}, a growing
class of workloads require \textit{joining} two columns of vectors within a query, such as semantic deduplication, entity resolution, and offline recommendation. %
We call this operation a \emph{vector join}.
It resembles a relational join but is far more compute-intensive due to performing hundreds to thousands of multiply-adds per vector pair.
Therefore, this computation pattern %
suits a GPU better than a CPU. %
We present a \textit{GPU-optimized vector join operator}, its exact and approximate variants, and integrate it into Sirius, a GPU-native analytics engine. Vector join can be expressed in SQL and integrated into a query plan mixed with conventional SQL operators.
We build vector joins using a new abstraction, the \emph{in-GPU vector join kernel}, which joins two batches of vectors that fit in GPU memory. Our kernel is implemented using NVIDIA cuVS brute-force search, with two additional optimizations: (1) a fused per-row threshold filter and (2) vector quantization without sacrificing exactness; together they speed up the join kernel by 7.2--9.7$\times$.
Built on top of the join kernel, the Sirius exact join is 10--91$\times$ and 400--7,400$\times$ faster than Faiss and DuckDB on the CPU, respectively; the Sirius partition-based approximate join is 3.0--18$\times$ faster than an index join over a GPU vector index (IVF-SQ) and 102--178$\times$ faster than DuckDB's HNSW index join on the CPU (index build time included).
On complex SQL queries with integrated vector joins, Sirius is 48--2,600$\times$ faster than DuckDB and 4.2--87$\times$ faster than MaxVec.
\end{abstract}

\maketitle
\pagestyle{plain}

\input{sections/1-intro}
\input{sections/2-back}
\input{sections/3-motiv}
\input{sections/4-exactjoin}
\input{sections/5-approx}
\input{sections/6-eval}
\input{sections/7-related}
\input{sections/8-concl}

\bibliographystyle{ACM-Reference-Format}
\bibliography{base,eval}

\clearpage
\appendix
\input{sections/11-appendix}
\input{sections/12-appendix-proof}

\end{document}

%% file: plotstyle.tex
\definecolor{cSirius}{HTML}{2A78D6}
\definecolor{cSiriusL}{HTML}{6DA7EC}
\definecolor{cApprox}{HTML}{1BAF7A}
\definecolor{cCuvs}{HTML}{EB6834}
\definecolor{cPQ}{HTML}{EDA100}
\definecolor{cCagra}{HTML}{8E44AD}
\definecolor{cFaiss}{HTML}{4A3AA7}
\definecolor{cDuck}{HTML}{6B6B6B}
\definecolor{cHnsw}{HTML}{E87BA4}
\definecolor{cFaissGpu}{HTML}{0E8C8C}
\colorlet{cIvfFlat}{cCuvs}
\definecolor{cEst}{HTML}{8A2BE2}
\pgfplotsset{
  vj/.style={grid=major, grid style={black!10}, tick label style={font=\footnotesize}, label style={font=\footnotesize},
    title style={font=\footnotesize, yshift=-3pt}, mark size=1.7pt, every axis plot/.append style={line width=0.9pt}},
  vjlegend/.style={hide axis, xmin=0, xmax=1, ymin=0, ymax=1, width=2cm, height=2cm, xlabel={}, ylabel={}, title={},
    legend style={at={(0.5,0.5)}, anchor=center},
    legend style={font=\footnotesize, draw=none, column sep=6pt, /tikz/every even column/.append style={column sep=10pt}}},
  sExact/.style={color=cSirius, mark=*},
  sLists/.style={color=cSiriusL, mark=o, densely dashed, mark options={solid}},
  sApprox/.style={color=cApprox, mark=diamond*},
  sApproxB/.style={color=cApprox, mark=diamond, densely dashed, mark options={solid}},
  sCuvs/.style={color=cCuvs, mark=square*},
  sIvff/.style={color=cCuvs, mark=square, densely dashed, mark options={solid}},
  sPQ/.style={color=cPQ, mark=star},
  sCagra/.style={color=cCagra, mark=triangle*},
  sFaiss/.style={color=cFaiss, mark=pentagon*},
  sDuck/.style={color=cDuck, mark=triangle*, mark options={rotate=180}},
  sHnsw/.style={color=cHnsw, mark=x},
  sFaissGpu/.style={color=cFaissGpu, mark=square*},
  sIvfFlat/.style={color=cCuvs, mark=square*},
  sIvfPq/.style={color=cPQ, mark=star},
  sEst/.style={densely dashed, mark options={solid, fill=white, draw=cEst}},
}

%% file: vector-join-style.tex
\definecolor{vjperrow}{HTML}{2563EB}
\definecolor{vjglobal}{HTML}{EA580C}
\definecolor{vjthresh}{HTML}{16A34A}
\colorlet{vjmode}{black}
\lstdefinestyle{vj}{
    language=SQL, basicstyle=\ttfamily\scriptsize,
    columns=fullflexible, keepspaces=true, showstringspaces=false,
    frame=none, aboveskip=0pt, belowskip=0pt,
    morekeywords={LATERAL,LIMIT},
    keywordstyle=\bfseries,
    moredelim=[is][\color{vjmode}\bfseries]{@}{@}}
\definecolor{vjkw}{HTML}{7C3AED}
\definecolor{vjfn}{HTML}{DB2777}
\definecolor{vjstr}{HTML}{0F766E}
\definecolor{vjarg}{HTML}{64748B}
\definecolor{vjcom}{HTML}{94A3B8}
\lstdefinestyle{vjcolor}{
    style=vj,
    keywordstyle=\color{vjkw}\bfseries,
    emph={sirius\_vector\_join,sirius\_knn\_join,array\_distance,array\_cosine\_distance},
    emphstyle=\color{vjfn},
    deletekeywords={index,INDEX,Index},
    stringstyle=\color{vjstr},
    commentstyle=\color{vjcom}}
\tcbset{vjcard/.style={blankest, left=1.5mm, right=1.5mm, top=0.5mm, bottom=0.5mm},
    vjmode/.style={before upper={\colorlet{vjmode}{#1}}}}
\newcommand{\vjrule}[1]{\par\vspace{0.8mm}\hrule height #1\vspace{0.8mm}}
\newcommand{\vjhead}[2]{\textcolor{#1}{\footnotesize\sffamily\bfseries #2}}
\newcommand{\vjrow}[1]{\begin{minipage}[c]{1.2em}\centering\rotatebox{90}{\footnotesize\sffamily\bfseries #1}\end{minipage}}

%% file: sections/1-intro.tex
\section{Introduction}\label{sec:introduction}

Vectors have become a standard data type in modern databases.
Embedding models turn unstructured data such as text and images into vectors whose distances reflect semantic similarity. Today, nearly every major database system, relational or dedicated vector database, stores vectors in columns and answers search queries, usually through an approximate nearest neighbor (ANN) index~\cite{PgvectorRepo, OracleAIVectorSearch, SQLServer2025Vector, SQLServerVectorIndex, MySQLHeatWaveVector, SnowflakeVector, BigQueryVectorSearch, AlloyDBScaNN, ClickHouseVSS, DuckDBVSS, WangMilvus21, PineconeDocs}.
A vector extension is also under way for the SQL standard~\cite{EisentrautSQL202y25}.

Beyond \rev{the vector search operators in databases}, which typically serve a small number of vectors per request, a growing class of workloads relates two columns of vectors, from the same or different tables. 
Following recent work~\cite{KimVectorJoin26}, we call this operation a \textit{vector join}.
Given two vector columns, a vector join returns the pairs of rows whose vectors are close, indicated by top-$k$ or a distance threshold. 
Vector join is the underlying algorithm for the semantic deduplication of training data~\cite{AbbasSemDeDup23, HuSieveIVF26, NeMoCurator}, entity resolution~\cite{SantanaEMJoin25, SantanaRibeiro23}, offline recommendation~\cite{WangAlibabaEGES18}, and batch retrieval~\cite{HuangFBRetrieval20, XiongANCE21}. Databricks recently reported that a good share of the vector search workloads on its platform are of this batch kind~\cite{DatabricksNearestByJoinBlog26}.
SQL engines have also started to expose vector joins directly, through a \texttt{NEAREST BY} clause~\cite{SparkNearestByJoin26, DatabricksNearestByJoinBlog26} or a vector search function that accepts a whole table of queries~\cite{BigQueryVectorSearchFn}.
The vector join is the latest chapter in the long history of similarity joins, which began in spatial and multidimensional databases~\cite{BrinkhoffSpatialJoin93, ShimSimJoin97, BohmKrebsKNNJoin04} and now targets learned embeddings at scale~\cite{XieSimJoin25, ChenDiskJoin25}.

A vector join resembles a relational join (e.g., equi-join), but the unique data type changes how it should be implemented. 
Vectors match by similarity rather than equality, and computing a similarity is far more expensive than comparing two keys: it takes one multiply-add per dimension and hundreds to thousands of dimensions per vector pair. The compute intensity makes vector joins difficult to support in conventional databases. 

Our key insight is that the vector join suits GPU better than CPU.
Under the common metrics, a distance is a dot product plus vector norms, so a many-to-many vector comparison is a dense matrix multiplication (GEMM). 
This is exactly the operation that GPU tensor cores are built for. %
Existing vector search libraries, such as NVIDIA cuVS~\cite{NvidiaCuVS26} and Faiss~\cite{JohnsonFaissGPU21}, have already supported various vector search operators in GPU, with many of them having a join shape (e.g., batched brute-force search in Faiss and all-neighbors in NVIDIA cuVS~\cite{ParkUMAP26}).
 We aim to enable a general form of vector join on GPU that can leverage these existing libraries as building blocks. 

In this paper, we study the vector join on GPU end to end.
We first define the vector join operator, its different modes (per-row top-$k$, global top-$k$, or threshold), and the APIs for SQL integration. 
We then build the operator on a new abstraction, the \textit{in-GPU vector join kernel}, which joins a batch of probe vectors with a batch of build vectors that fit in GPU memory. This abstraction separates the vector computation from memory management. Both exact and approximate joins use the join kernel as their building block and differ only in which batches they join with it. We implement the operator in Sirius, a state-of-the-art GPU-native SQL engine~\cite{Yogatama26}.

\noindent\textbf{Join kernel.}
Our join kernel extends the existing GEMM-based brute-force search in the NVIDIA cuVS with two performance optimizations. The first optimization allows the join kernel to take a \textit{per-row threshold bound} as a filter, which avoids returning outputs for all pairs of vectors thereby reducing GPU memory footprint. 
The second optimization first runs the GEMM on quantized copies of the vectors (half-precision FP16, or scalar-quantized INT8) and then re-scores the surviving pairs with the full-precision FP32 vectors. This is a common method for reducing computation while still getting exact results.

\noindent\textbf{Exact vector join.}
The exact vector join splits both tables into blocks independent of the vector values and calls the join kernel on every pair of probe and build blocks, as in a block nested-loop join.
When a vector join runs in a per-row or global top-$k$ mode, the join kernel's per-row threshold bound can reduce each kernel's output size. Furthermore, the outputs of previously executed kernels on the same probe data can tighten the threshold bound to reduce the output size even more. We therefore develop an optimization to tighten the bound across join kernels. 

\noindent\textbf{Approximate vector join.}
The exact join's runtime is quadratic to the input table size, which does not scale when the input data is very large. 
In a conventional database, the classic solution to this problem is a partitioned join, such as GRACE hash join~\cite{KitsuregawaGrace83}, which co-partitions the build and probe tables using the same partition function such that each partition is small and easy to handle. 
Following the same insight, our approximate vector join co-partitions the input tables with $k$-means clustering, which places nearby vectors in the same partition, so that each probe vector is joined only with its few nearest build partitions.
Within each partition, Sirius runs the exact vector join algorithm. 

\noindent\textbf{System integration.}
Figure~\ref{fig:contrib} shows how vector join fits into Sirius, with the components added in this paper shown in green.
A user submits a SQL query to the frontend database (e.g., DuckDB); the query can contain vector joins, expressed either in plain SQL or through a new table function.
The Sirius planner recognizes the vector join in the query plan and plans it like a relational join, so that the query optimizer can apply standard optimizations such as join reordering and filter pushdown.
During execution, the relational operators run on cuDF, and the vector join operator calls the join kernel, which we add to the NVIDIA cuVS library.
The vector join operator also uses the existing buffer manager of Sirius (e.g., spilling to host memory) to process tables larger than GPU memory.

\input{contrib-overview}

We evaluate vector join both as a standalone operator and within complex SQL queries that mix relational and vector join operators.
We first evaluate the join kernel: our two optimizations make it 7.2--9.7$\times$ faster than the existing brute-force search in NVIDIA cuVS.
Built on the join kernel, the exact join is 10--91$\times$ faster than Faiss and 400--7,400$\times$ faster than DuckDB on the CPU.
For the approximate join, the partitioned join is 3.0--18$\times$ faster than an index nested loop join over a GPU vector index (IVF-SQ) and 102--178$\times$ faster than DuckDB's HNSW index join on the CPU (index build time included).
Finally, on complex SQL queries, Sirius is 48--2,600$\times$ faster than DuckDB on the CPU and 4.2--87$\times$ faster than MaxVec~\cite{MaxVec26}, a hybrid CPU-GPU SQL engine with vector search. %

Overall, this paper makes the following key contributions: 
\begin{itemize}[leftmargin=*]
  \item \textbf{Formalize the vector join abstraction}: We propose vector join as a first-class OLAP operator, develop three operational modes, and design the SQL interfaces. 
  \item \textbf{GPU vector join design}: We design and optimize an in-GPU vector join kernel, and use it as a building block to develop exact and approximate vector joins.
  \item \textbf{Integration and evaluation}: We integrate our improvements into the NVIDIA cuVS library and our vector join into Sirius, an open-source GPU-native analytics engine, and conduct extensive performance evaluation. 
\end{itemize}

The rest of the paper is organized as follows.
Section~\ref{sec:background} gives background on vectors and GPU data processing. Section~\ref{sec:gpu-vector-join} motivates running vector joins on the GPU and introduces the vector join kernel abstraction. Sections~\ref{sec:exact-join} and~\ref{sec:approx-join} present the exact and approximate joins, respectively.
Section~\ref{sec:evaluation} evaluates vector join. Section~\ref{sec:related} discusses related work and Section~\ref{sec:conclusion} concludes the paper.

%% file: contrib-overview.tex
\definecolor{cNewBox}{HTML}{2E7D32} %
\providecommand{\siriuslogo}{%
  \raisebox{-0.3\height}{\includegraphics[height=12pt]{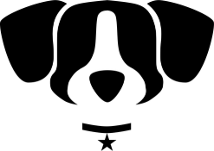}}\hspace{3pt}}
\begin{figure}[t]
\centering
\begin{tikzpicture}[font=\small, >=stealth, x=1pt, y=1pt,
  old/.style={draw=black!45, fill=black!4, rounded corners=1.5pt, align=center, inner sep=1pt},
  new/.style={draw=cNewBox, fill=cNewBox!13, rounded corners=1.5pt, align=center, inner sep=1pt, line width=0.7pt},
  arr/.style={->, draw=black!65}]
\node[old, minimum width=240pt, minimum height=26pt] (fe) at (120,-13) {};
\node[align=center] at (63,-13) {\textbf{Frontend database}\\(e.g., DuckDB~\cite{RaasveldtDuckDB19})};
\node[new, minimum width=107pt, minimum height=15pt] (tvf) at (179.5,-13) {\texttt{sirius\_vector\_join()}};
\draw[draw=black!65, rounded corners=2pt, line width=0.6pt] (0,-38) rectangle (240,-120);
\node[anchor=west, inner sep=0pt] at (5,-47) {\siriuslogo\textbf{Sirius}: GPU-native SQL engine~\cite{Yogatama26}};
\node[old, minimum width=232pt, minimum height=22pt] (plan) at (120,-67) {};
\node at (63,-67) {Planner};
\node[new, minimum width=107pt, minimum height=15pt] (vjplan) at (179.5,-67) {Vector join planning};
\node[old, minimum width=113pt, minimum height=28pt] (rel) at (60.5,-101) {Relational operators\\{\color{black!70}filter, join, aggregate}};
\node[new, minimum width=113pt, minimum height=28pt] (vj) at (179.5,-101) {Vector join operators\\{\color{black!70}exact $\mid$ approximate}};
\node[old, minimum width=113pt, minimum height=28pt] (cudf) at (60.5,-148) {\textbf{cuDF}~\cite{NvidiaCuDF26}};
\node[old, minimum width=113pt, minimum height=28pt] (cuvs) at (179.5,-148) {};
\node at (149,-148) {\textbf{cuVS}~\cite{NvidiaCuVS26}};
\node[new, minimum width=58pt, minimum height=23pt] (kernel) at (204,-148) {Vector join\\kernel};
\draw[arr] (fe.south) -- (120,-38);
\draw[arr] (plan.south -| rel.north) -- (rel.north);
\draw[arr] (plan.south -| vj.north) -- (vj.north);
\draw[arr] (rel.south) -- (cudf.north);
\draw[arr] (vj.south) -- (cuvs.north);
\end{tikzpicture}
\caption{Vector join in Sirius---\normalfont{Green boxes are added in this paper; gray boxes are existing modules.}}
\label{fig:contrib}
\end{figure}
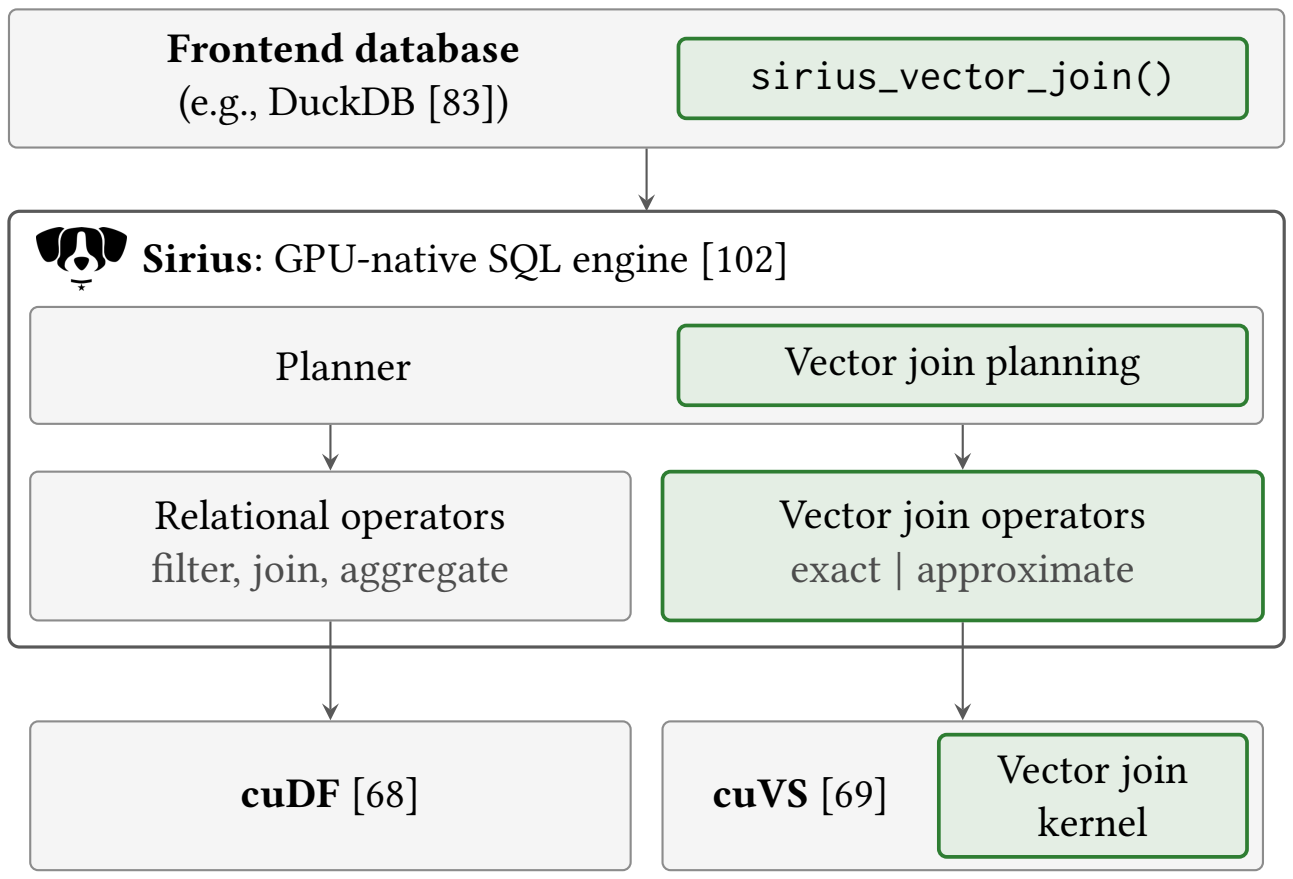

%% file: sections/2-back.tex
\section{Background}\label{sec:background}

This section first reviews embeddings/vectors in the context of database systems (Section~\ref{subsec:embeddings-and-vectors}), and then discusses background in vector search (Section~\ref{subsec:vector-search}), similarity join (Section~\ref{subsec:similarity-join}), and GPU-accelerated data processing (Section~\ref{subsec:gpu-data-processing}).

\subsection{Embeddings and Vectors}\label{subsec:embeddings-and-vectors}

A vector embedding is a fixed-length array of numbers that a machine learning model produces from a piece of data, such as a passage of text, an image, an audio clip, or a table row.
Modern embedding models produce vectors with hundreds to thousands of dimensions.
The model is trained so that geometric proximity in the embedding space reflects semantic similarity: similar inputs map to nearby vectors, and unrelated inputs map farther apart.
Comparing two objects semantically therefore reduces to computing a distance or similarity score between their vectors, most commonly Euclidean (L2) distance, cosine similarity, or inner product.
All three can be computed from dot products and vector norms (Section~\ref{subsec:join-kernel}).
We use the terms \emph{embedding} and \emph{vector} interchangeably in this paper.

Relational databases store embeddings as a column, with either a dedicated \texttt{VECTOR} type~\cite{PgvectorRepo, SnowflakeVector, SQLServer2025Vector, MySQLHeatWaveVector} or an existing array type~\cite{DuckDBVSS, ClickHouseVSS, BigQueryVectorSearchFn, DatabricksNearestByJoinBlog26}.
An embedding model either runs outside the database and its output is loaded like any other attribute, or runs during query execution as a SQL function~\cite{SnowflakeAIEmbed, BigQueryGenerateEmbedding, HeatWaveMLEmbedRow, SQLServerAIGenerateEmbeddings, DatabricksAIQuery26, PgVectorizeRepo, DuckDBQuackformers}.
Either way, the embeddings reach the execution engine as a column of fixed-length vectors, and similarity computation becomes an ordinary relational operation.

\subsection{Vector Search}\label{subsec:vector-search}

A vector search returns the top nearest neighbors of some number of query vectors from a dataset under a distance metric. $k$-nearest neighbors returns the closest $k$ neighboring vectors while \textit{eps}-nearest neighbors returns the closest neighbors whose distances are less than some \textit{eps} threshold. The two can also be combined, for example, bounding an \textit{eps}-neighbors with a max $k$ to bound the resulting candidate lists.
An \textit{exact} search returns the exact nearest neighbors. Brute force is an exact search that exhaustively compares the query vector with every vector in the table, at a cost that can be quadratic to the input table size. %

An approximate nearest neighbor (ANN) search trades quality for speed and indexing complexity by building a machine learning model to reduce distance computations and/or shrinking the sizes of the vectors to reduce the cost of each distance. Common ANN methods for high dimensional vectors include cluster-based approaches like IVF~\cite{JegouPQ11} and graph-based approaches like HNSW~\cite{MalkovYashunin20} and CAGRA~\cite{OotomoCAGRA24}. Note that these approaches are not mutually exclusive and can be used together. 

Vector search originated in the industry of recommender systems and dedicated vector databases began surfacing around the time generative AI, specifically retrieval augmented generation (RAG) and agentic AI gained popularity. Needless to say, vector embeddings are spreading quickly through the data processing landscape, recently becoming a first-class feature of several relational engines~\cite{StonebrakerPavloAround24, ZhangPgLimits24}.
Relational databases typically adopt vector search through the specification of a vector type, distance functions, and an ANN index, so the query optimizer can answer such a query with an index scan and compose it with filters and joins.

The SQL standard does not yet include vector search, although an extension is in progress~\cite{EisentrautSQL202y25}.
Today, the syntax for vector search differs across systems, from \texttt{ORDER BY} with a \texttt{LIMIT}~\cite{PgvectorRepo, DuckDBVSS, OracleAIVectorSearch} to a direct \texttt{VECTOR\_SEARCH} table function~\cite{BigQueryVectorSearchFn, SQLServerVectorSearchFn, DatabricksVectorSearchFn26}.
In all these systems, the query side can be a single vector or a batch of vectors submitted by a client; when the vector search is performed on a relation, potentially produced by upstream operators, the search becomes a \textit{vector join}.

\subsection{Similarity Join}\label{subsec:similarity-join}

Similarity joins began in low-dimensional geospatial databases with the R-tree spatial join~\cite{BrinkhoffSpatialJoin93}.
Later work extended them to high-dimensional feature vectors~\cite{ShimSimJoin97, BohmEGO01, XiaGorder04}, brought them into database systems~\cite{ChaudhuriSSJoin06, ArasuDataCleaning11, SilvaSimJoinOp10}, and scaled them out across multiple machines~\cite{LuKNNMapReduce12, XieSimba16}.
These earlier joins targeted strings, geospatial data, or vectors of at most 64 dimensions. 
For many of the traditional geospatial indexing structures (e.g., R-trees, KD-trees, quad-trees, and ball-trees), the effectiveness of pruning degrades as the intrinsic dimensionality grows, comparing every vector pair in the worst case~\cite{WeberVAFile98}. This phenomenon happens because of fundamental assumptions underlying the algorithms, as the distances from a point to its nearest and farthest neighbors become nearly equal~\cite{BeyerNNMeaningful99} in higher dimensions.
Today, similarity joins run over learned embeddings of text and images, which have far more dimensions, from 96 (DeepImage 1B) to 512 (CLIP ViT-B/32) all the way up to 3,072 (OpenAI text-embedding-3-large).
These are the datasets that vector joins target in this paper. 

Modern SQL engines are beginning to expose vector joins directly.
BigQuery's \texttt{VECTOR\_SEARCH} accepts a whole table of queries~\cite{BigQueryVectorSearchFn}, and Spark adds a \texttt{NEAREST BY} clause for the per-row top-$k$ join, evaluated over the full cross product~\cite{ApacheSparkJIRA56395, SparkNearestByJoin26}.
Databricks runs the same clause with a fused GEMM operator, or with an IVF index built ahead of time for an approximate join~\cite{DatabricksNearestByJoinBlog26}.
DuckDB offers brute-force join macros~\cite{DuckDBVSS}, an HNSW index join~\cite{DuckDBVSSBlog24}, and recently a \texttt{NEAREST BY}~\cite{DuckDBNearestByPR24137} clause.
Recent algorithms target approximate joins~\cite{XieSimJoin25, ChenDiskJoin25, KimVectorJoin26} (Section~\ref{sec:related}).

\subsection{GPU-Accelerated Data Processing}\label{subsec:gpu-data-processing}

GPUs feature highly parallel computation and high memory bandwidth, and many SQL engines use them for analytics~\cite{GovindarajuGPUDBOps04, FangGPUQP07, HeGPUJoins08, HeavyDB, Kinetica, AramburuTheseus25, HeTQP22, InterlandiCoddSpeed26}.
Microsoft's TQP compiles SQL into tensor programs~\cite{HeTQP22}, and its successor CoddSpeed brings GPU execution to a commercial cloud data warehouse~\cite{InterlandiCoddSpeed26}.
We build our vector join on Sirius, an open-source GPU-native SQL engine that delivers good performance and cost efficiency~\cite{Yogatama26}. %

Besides conventional SQL queries, several libraries exist that support vector processing, indexing, and search on GPU, such as Faiss~\cite{JohnsonFaissGPU21} and NVIDIA cuVS~\cite{NvidiaCuVS26}. 
Research has extended GPU search to new indexing algorithms, larger-than-memory data, CPU--GPU cooperation, and ray-tracing cores~\cite{ZhaoSONG19, GrohGGNN22, KarthikBANG24, ZhangRummy24, TianFusionANNS25, LiuJuno24}. 
Commercial systems have widely adopted index building on GPU for acceleration~\cite{ElasticGPUIndexing, OpenSearchGPU25, SolrCuVS, OracleVectorIndexService} while some databases perform index search on GPUs as well, such as Milvus~\cite{MilvusGPUIndex} and Kinetica~\cite{KineticaVectorSearch}. %

%% file: sections/3-motiv.tex
\section{GPU Vector Join}\label{sec:gpu-vector-join}

\input{quadrant}

While vector search libraries are often used in systems that perform both online and offline search, the recent adoption of first-class operators for vector search in SQL databases has largely been limited to an OLTP-shape query (Figure~\ref{fig:quadrant})---it is a point (or sometimes a small batch) lookup that often uses an approximate index and tends to be latency sensitive. In contrast, the vector join is inherently an OLAP-shape query, which is throughput bound. 

In this section, we make the case that the GPU is well suited to vector join processing (Section~\ref{subsec:why-gpu}) and then define the SQL interface for vector join (Section~\ref{subsec:vector-join-interface}). We introduce a \textit{vector join kernel} as a building block for the general vector join operator (Section~\ref{subsec:join-kernel}) and develop an optimization to improve its performance (Section~\ref{subsec:exact-codes}). 

\subsection{Why GPU?}\label{subsec:why-gpu}

A vector join is nearly always more compute-intensive than a relational join. We use the exhaustive algorithm as an example here but the conclusion applies to other vector join algorithms as well.
Comparing two vectors with a distance function based on a matrix multiplication, such as L2 or Cosine distance, takes one multiply-accumulate (MAC) per dimension, and an exhaustive exact join on flat vectors compares every pair, so joining $m$ probe rows with $n$ build rows of $d$ dimensions takes $mnd$ MACs.
For 10k probe rows and 10M build rows of 1,024 dimensions, that is about $10^{14}$ MACs. In contrast, a hash equijoin with the same row counts does only about $10^7$ hash-table operations. %
Furthermore, the $mn$ dot products are a matrix multiplication (GEMM), which has been heavily optimized for modern GPUs: thousands of cores compute in parallel, and tensor cores can further improve GEMM performance on the FP16 and INT8 inputs~\cite{MarkidisTensorCores18}.

\begin{table}[h]
\centering\small
\begin{tabular}{@{}lrr@{}}
\toprule
Peak rate & CPU & GPU \\
\midrule
FP32 compute & 3.6 TFLOPS & 27.8 TFLOPS \\
FP16 tensor-core compute & --- & 111 TFLOPS \\
\bottomrule
\end{tabular}
\caption{Peak TFLOPS on CPU and GPU---\normalfont{CPU: AMD 3975WX with 32 cores. GPU: RTX A5000}}
\label{tab:gpu-peaks}
\end{table}

Table~\ref{tab:gpu-peaks} compares the compute power in peak TFLOPS for CPU and the GPU on our evaluation machine.
GPU has much higher TFLOPS ($8\times$ in FP32 and $31\times$ with FP16 tensor cores). 
While a \rev{single-query} vector search is often memory latency bound, a vector join with a large number of probe vectors is compute bound, where GPU has the largest advantage.

\subsection{Vector Join Interface}\label{subsec:vector-join-interface}

Given a probe relation $R$ and a build relation $S$, a vector join returns the pairs $(r, s) \in R \times S$ that satisfy a similarity condition. Based on existing vector search operators, we design vector join to support the following three modes.  

\begin{itemize}[leftmargin=*]
    \item \emph{Per-row top-$k$} ($R \rkjoin S$): For each $r \in R$, the $k$ rows of $S$ nearest to $r$ are returned. Examples: offline recommendation~\cite{WangAlibabaEGES18} and batch retrieval~\cite{HuangFBRetrieval20, XiongANCE21}.
    \item  \emph{Global top-$k$} ($R \gkjoin S$): The $k$ pairs in $R \times S$ with the smallest distance are returned. Examples: data curation and exploratory analysis~\cite{XiaoTopkJoin09, KimShimTopk12}. %
    \item \emph{Threshold} ($R \rangejoin S$): Every pair with $\delta(r, s) \le \varepsilon$ is returned.  Examples: semantic deduplication~\cite{AbbasSemDeDup23, HuSieveIVF26, NeMoCurator} and entity resolution~\cite{SantanaEMJoin25, SantanaRibeiro23}.
\end{itemize}

We use $\overline{\bowtie}$ for an exact vector join and $\widetilde{\bowtie}$ for an approximate vector join (details explained in Sections~\ref{sec:exact-join} and \ref{sec:approx-join}). An approximate join has the same three modes but the returned results do not have a 100\% recall. $\egkjoin$ and $\erangejoin$ are commutative operators while $\erkjoin$ is not. For the approximate counterparts, all three modes ($\arkjoin$, $\agkjoin$, and $\arangejoin$) may return different results when $R$ and $S$ swap, since the results are approximate. 

\input{vector-join-modes}

Sirius supports the following two interfaces to integrate vector join into SQL, as shown in Table~\ref{tab:vector-join-api}, 

\input{vector-join-tvf}

\paragraph{Native SQL interface:} Users write the queries that DuckDB already accepts: a \texttt{LATERAL} subquery for a per-row top-$k$ join, a cross product ordered by distance with \texttt{LIMIT} for a global top-$k$ join, and a join with a distance predicate for a threshold join.
Sirius recognizes these three shapes in DuckDB's optimized plan, replaces each with its vector join operator, and keeps the rest of the plan unchanged.
By default Sirius runs the exact join; \texttt{SET vector\_join\_search\_mode = \sq{approx}} selects an approximate join, and Sirius then chooses the join algorithm and its parameters with its cost model (Section~\ref{sec:approx-join}).

\paragraph{Table function interface:} \texttt{sirius\_vector\_join} (Table~\ref{tab:tvf-signature}) names the mode explicitly with \texttt{join\_mode} and exposes every option of the join. A user states what the join must return with \texttt{search\_mode}, and may also state how it is executed: \texttt{algorithm} selects one of the join algorithms of Table~\ref{tab:join-analogy}, and the remaining arguments belong to that algorithm. For the partitioned join, these are the partition function (currently $k$-means), the number of partitions, and the number of partitions that each probe row visits (Section~\ref{sec:approx-join}); for the index nested loop join, an existing vector index is specified.

\paragraph{Integration with Sirius:} A SQL query rarely contains a vector join alone: a vector join's inputs may be filtered or joined first, and its output may be aggregated.
We integrate vector join as a regular operator of Sirius and mix it with relational operators as one query plan, and use the Sirius buffer manager to support larger than GPU datasets. 
A vector join operator reports its output cardinality to DuckDB's optimizer, which uses it to determine the join order between vector joins and regular joins. 

\subsection{The Building Block: In-GPU Vector Join Kernel}\label{subsec:join-kernel}

Our proposed vector join operator can support arbitrary input data size that can be larger than GPU and even host memory capacity. 
To reduce the overall complexity and to enable a modular design, we develop the general vector join operator through an \textit{in-GPU vector join kernel} as a building block, which focuses on the scenario where tables fit in GPU memory\footnote{Practically, only the build table needs to fit in memory.}. 
This abstraction decouples the complexity of memory management and vector computation. This decoupling is a technique that already exists in Sirius, which uses cuDF for in-memory operators and does memory management in Sirius itself (Figure~\ref{fig:contrib}). The rest of this section focuses on the design of the vector join kernel. Later Sections~\ref{sec:exact-join} and \ref{sec:approx-join} explain how exact and approximate joins use it as a building block. 

While there are three modes for a general vector join, we observe that they all can reduce to a \textit{per-row threshold join} as the basic operator. 
To this end, we define the \textit{vector join kernel} between a probe table $R$ and a build table $S$, under a threshold array $L$ (a threshold $L_r$ per row $r \in R$) as below: 
\[
  \mathrm{kernel}(R, S, L) :=  \{(r, s, d) \mid (r, s) \in R \times S, d=\delta(r, s) \leq L_r\},
\]

This join kernel can support all the three modes: For a threshold join, all $L_r$'s can take the same value $\epsilon$. 
For a per-row top-$k$ join, the per-row threshold can take a value that is larger but close to the $k$-th distance bound for each row in $R$. For a global top-$k$ join, all $L_r$'s take the same value determined by the $k$-th distance bound for all pairs of vectors. 
For both top-$k$ modes, the bound can enable a performance optimization that progressively tighten the threshold bound across join kernels, which we will explain in Section~\ref{subsec:exact-bound}. 

Sirius computes the exact join kernel using a specialized brute-force epsilon-nearest neighbors primitive.
For vectors $r$ and $s$, the squared Euclidean distance expands~\cite{nolet2022gpu} to
\[
  \lVert r-s\rVert^2=\lVert r\rVert^2+\lVert s\rVert^2-2\,(r\cdot s).
\]

If we consider $R$ and $S$ as matrices where each row is a vector, the dot products $(r \cdot s)$ become $RS^\top$, which is a matrix multiplication (GEMM) operation that GPU tensor cores are optimized for. 
While we use the Euclidean distance as an example, other distance metrics, e.g., cosine and inner product, can also map to GEMM~\cite{JohnsonFaissGPU21, NvidiaCuVS26}. 
Each call to the GEMM kernel takes one batch of probe rows $R_i$ and one batch of build rows $S_j$ 
and computes $R_iS_j^\top$, which is tile $(i,j)$ of $RS^\top$. 
Sirius builds the GEMM kernel into a new epsilon-nearest neighbors API in NVIDIA cuVS, with a special extension that  
accepts an array of distance thresholds for the distance filter $L$ (one for each row) and fuses the filter with the distance computations. That is, the distances of a tile are compared with the thresholds $L$ while they are still in registers in the GPU, and only the pairs within the thresholds are written to GPU memory.

The GEMM-based implementation described above is only one possible implementation of the join kernel, and other implementations exist. For example, a kernel can search an approximate vector index, or compare the vectors after reducing their dimensionality (e.g., with a random projection or product quantization), to deliver better throughput at lower recall. This becomes an \textit{approximate join kernel}. The exhaustive exact join kernel can be used in both exact and approximate joins. In contrast, an approximate join kernel can be used only in an approximate vector join. Since a general vector join uses the join kernel as a building block, any performance optimizations to the join kernel can lead to speedup for vector joins. We leave the exploration of other join kernel designs to future work.

\subsection{Optimization: Quantized Vectors}\label{subsec:exact-codes}

A key performance bottleneck in the exact join kernel is the GEMM computation. While the exact ratios depend on the GPU architecture, on the tensor cores of our GPU (Table~\ref{tab:gpu-peaks}), multiplying FP16 numbers is about four times faster than FP32, and the peak rate for INT8 numbers is twice that for FP16.
We therefore leverage this hardware property and use \textit{quantized vectors}, i.e., each dimension stored in half precision (FP16, 2 bytes) or scalar quantized to 1 byte (INT8), in place of the original FP32 vector values, so that the multiplications are significantly accelerated, without sacrificing exactness.

\paragraph{Quantizing the vectors}
FP16 quantization rounds each dimension of a vector to the nearest FP16 value.
INT8 scalar quantization maps each dimension to one of 256 levels with a single step size shared by all dimensions.
If a few dimensions have a much wider range than the others, they force a large step size and the remaining dimensions lose most of their precision.
Sirius therefore applies a random rotation to the vectors before INT8 quantization~\cite{AshkboosQuaRot24}, which spreads the range evenly over all dimensions and leaves the distances unchanged. Cheaper transforms with the same purpose exist, such as a randomized Hadamard transform; we have not evaluated them.

Within a join kernel, Sirius computes the quantized vectors of the build table if they do not already exist. For a general vector join, the quantized vectors may be reused across multiple join kernels that share the same build table; we use this optimization when applicable. The quantized vectors of the probe table are always computed within the join kernel.

\paragraph{Choosing the precision}
INT8 vectors are half the size of FP16 vectors and their GEMM is faster; but INT8 is a coarser quantization leading to more %
pairs passing the filter and re-scored in FP32, and also longer %
time for computing the quantization. %
Sirius therefore estimates the time of the join with each precision and uses the cheaper one. It uses INT8 vectors when the probe table is large enough to repay computing them (from about 10k probe rows in our experiments) and $k$ is small; otherwise it uses FP16 vectors.

\paragraph{Filtering on the quantized vectors}
Computing with the quantized vectors is faster, but the distance between two quantized vectors is not the distance between the original vectors. Therefore, a kernel that uses the quantized vectors alone would no longer return the exact answer.
Our join kernel therefore uses the quantized vectors only as a filter: the GEMM over the quantized vectors removes the pairs that cannot possibly be within the threshold $L$, and the full-precision distance is computed only for the remaining pairs, which are a much smaller subset of all the vector pairs.

Let $r'$ and $s'$ be the quantized vectors of $r$ and $s$.
Since $\delta(r', s') \neq \delta(r, s)$ in general, we cannot use $\delta(r', s') \leq L_r$ as the filter: a pair of the answer whose distance is slightly below $L_r$ may have a quantized distance above $L_r$, and the filter would remove it.
However, the quantization has a bounded error, so the kernel can filter with a slightly larger threshold $L'_r$ that no pair of the answer exceeds.

Let $e_x=\lVert x-x'\rVert$ be the quantization error of a vector $x$, which Sirius records when it computes the quantized vector, and let $e=\max_{s\in S} e_s$ be the largest quantization error of a build row and $e_r$ be the quantization error of the probe row $r$.
With $\delta$ the squared Euclidean distance, the kernel filters the quantized vectors with the threshold
\[
  L'_r=\bigl(\sqrt{L_r}+e_r+e\bigr)^2+\eta_r ,
\]
where $\eta_r$ bounds the rounding errors of the computation.

\begin{lemma}
If $\delta(r, s) \leq L_r$, then $\delta(r', s') \leq L'_r$.
\end{lemma}

\noindent\emph{Proof sketch.}
By the triangle inequality, $\lVert r'-s'\rVert\leq\lVert r-s\rVert+e_r+e$, which gives the first term of $L'_r$.
The GEMM computes $\delta(r', s')$ in floating point, and the tensor cores round its partial sums toward zero~\cite{FasiTensorCores21}; $\eta_r$ covers this rounding~\cite{Higham02} and that of the threshold itself. Appendix~\ref{sec:proof} gives the full proof and the error values. %

The filter therefore never removes a pair of the answer.
It may keep pairs outside the answer, so Sirius re-scores every surviving pair in full precision, using the FP32 rows, and returns only the pairs within $L_r$.
The kernel thus returns exactly the pairs that an FP32 kernel returns.
The same argument holds for INT8 vectors and for inner-product joins, with different widening terms. 

%% file: quadrant.tex
\begin{figure}
    \centering
    \definecolor{accent}{HTML}{2A78D6}
    \begin{tikzpicture}[
        font=\small\sffamily,
        cell/.style={draw=accent!85!black, fill=accent!#1, rounded corners=2pt, line width=0.8pt,
        minimum width=3.1cm, inner xsep=2pt, minimum height=1.15cm, align=center,
        font=\small\sffamily\bfseries},
        open/.style={cell=#1, dashed, line width=1.1pt},
        ex/.style={font=\scriptsize\sffamily\mdseries},
        ax/.style={font=\small\sffamily\bfseries, align=center},
        flow/.style={-{Latex[length=2.2mm]}, thick, black!55},
    ]

        \node[cell=10] (r1) at (0,0)      {Index search\\[1pt]{\scriptsize\sffamily\mdseries E.g., B-tree, hash index}};
        \node[cell=36] (r2) at (0,-1.7)   {Join\\[1pt]{\scriptsize\sffamily\mdseries E.g., hash join, NLJ}};
        \node[cell=24] (v1) at (3.75,0)   {\rev{Vector index search}\\[1pt]{\scriptsize\sffamily\mdseries E.g., HNSW, IVF, CAGRA}};
        \node[open=62] (v2) at (3.75,-1.7) {Vector join\\[1pt]{\scriptsize\sffamily\mdseries This paper}};

        \draw[flow] (r1) -- (r2);
        \draw[flow] (v1) -- (v2);
        \draw[flow] (r1) -- (v1);
        \draw[flow] (r2) -- (v2);

        \node[ax, anchor=south] at ([yshift=3pt]r1.north) {Conventional};
        \node[ax, anchor=south] at ([yshift=3pt]v1.north) {Vector};

        \node[ax, anchor=east, inner xsep=0pt] at ([xshift=-6pt]r1.west) {OLTP-\\shape};
        \node[ax, anchor=east, inner xsep=0pt] at ([xshift=-6pt]r2.west) {OLAP-\\shape};
    \end{tikzpicture}
    \captionsetup{textfont=normalfont}
    \caption{\textbf{\rev{Index search vs.\ join} over conventional and vector data.}}
    \label{fig:quadrant}
\end{figure}
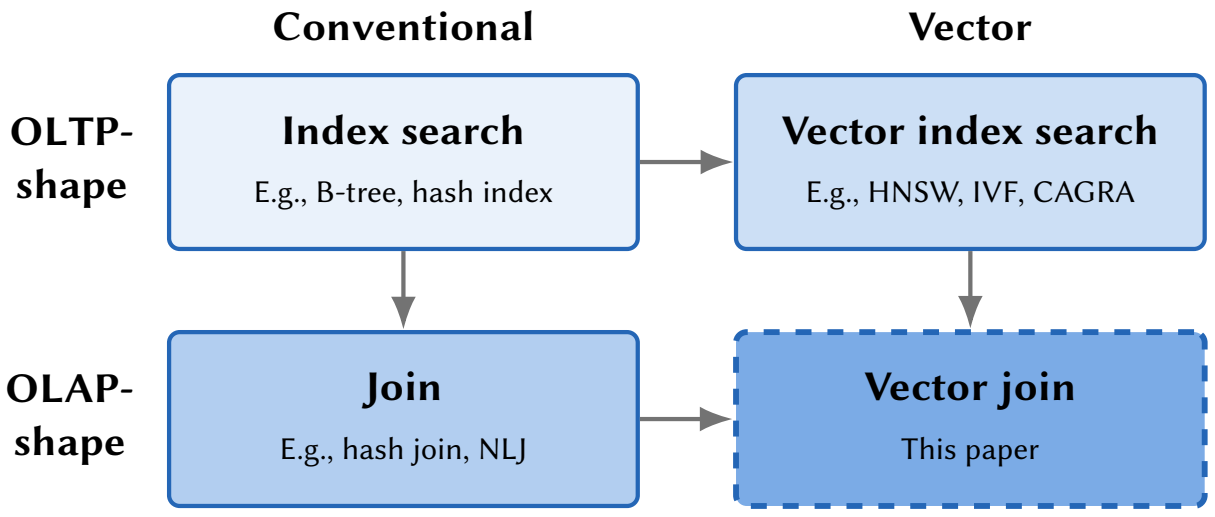

%% file: vector-join-modes.tex
\begin{table*}[t]
    \centering
    \vjrule{\heavyrulewidth}
    \makebox[1.2em]{}%
    \begin{minipage}{\dimexpr\textwidth-1.2em\relax}
        \begin{tcbraster}[raster columns=3, raster equal height=rows, raster before skip=0pt, raster after skip=0pt]
            \begin{tcolorbox}[blankest, halign=center]\vjhead{vjperrow}{Per-row top-$k$}\end{tcolorbox}
            \begin{tcolorbox}[blankest, halign=center]\vjhead{vjglobal}{Global top-$k$}\end{tcolorbox}
            \begin{tcolorbox}[blankest, halign=center]\vjhead{vjthresh}{Threshold}\end{tcolorbox}
        \end{tcbraster}
    \end{minipage}
    \vjrule{\lightrulewidth}

    \vjrow{Native SQL}%
    \begin{minipage}[c]{\dimexpr\textwidth-1.2em\relax}
        \begin{tcbraster}[raster columns=3, raster equal height=rows, raster before skip=0pt, raster after skip=0pt]
            \begin{tcolorbox}[vjcard, vjmode=vjperrow]
                \begin{lstlisting}[style=vj,label={lst:sql-per-row}]
SELECT R.id, nn.id, nn.dist
FROM R, @LATERAL@ (
  SELECT S.id,
    array_distance(R.emb, S.emb) AS dist
  FROM S @ORDER BY dist LIMIT 5@) nn;
\end{lstlisting}
            \end{tcolorbox}
            \begin{tcolorbox}[vjcard, vjmode=vjglobal]
                \begin{lstlisting}[style=vj,label={lst:sql-global}]
SELECT R.id, S.id,
  array_distance(R.emb, S.emb) AS dist
FROM R, S
@ORDER BY dist LIMIT 5@;
\end{lstlisting}
            \end{tcolorbox}
            \begin{tcolorbox}[vjcard, vjmode=vjthresh]
                \begin{lstlisting}[style=vj,label={lst:sql-threshold}]
SELECT R.id, S.id,
  array_distance(R.emb, S.emb) AS dist
FROM R JOIN S
  @ON array_distance(R.emb, S.emb) <= 5@;
\end{lstlisting}
            \end{tcolorbox}
        \end{tcbraster}
    \end{minipage}
    \vjrule{\heavyrulewidth}

    \vjrow{TVF}%
    \begin{minipage}[c]{\dimexpr\textwidth-1.2em\relax}
        \begin{tcbraster}[raster columns=3, raster equal height=rows, raster before skip=0pt, raster after skip=0pt]
            \begin{tcolorbox}[vjcard, vjmode=vjperrow]
                \begin{lstlisting}[style=vj,label={lst:tvf-per-row}]
SELECT * FROM sirius_vector_join(
  'R', 'emb', 'S', 'emb',
  @join_mode => 'per-row', k => 5@);
\end{lstlisting}
            \end{tcolorbox}
            \begin{tcolorbox}[vjcard, vjmode=vjglobal]
                \begin{lstlisting}[style=vj,label={lst:tvf-global}]
SELECT * FROM sirius_vector_join(
  'R', 'emb', 'S', 'emb',
  @join_mode => 'global', k => 5@);
\end{lstlisting}
            \end{tcolorbox}
            \begin{tcolorbox}[vjcard, vjmode=vjthresh]
                \begin{lstlisting}[style=vj,label={lst:tvf-threshold}]
SELECT * FROM sirius_vector_join(
  'R', 'emb', 'S', 'emb',
  @join_mode => 'threshold', eps => 5@);
\end{lstlisting}
            \end{tcolorbox}
        \end{tcbraster}
    \end{minipage}
    \vjrule{\lightrulewidth}

    \captionsetup{textfont=normalfont}
    \caption{
    \textbf{SQL interfaces for vector join}---Native SQL (top) and table function (bottom) interfaces for each vector join mode. 
    }
    \label{tab:vector-join-api}
\end{table*}

%% file: vector-join-tvf.tex
\begin{table}[t]
    \centering
    \begin{tcolorbox}[vjcard, enhanced, frame hidden, interior style={fill=black!5}, arc=2pt, boxsep=3pt]
        \begin{lstlisting}[style=vjcolor,basicstyle=\ttfamily\footnotesize,label={lst:table-function}]
sirius_vector_join(
  left_table,    -- probe table R
  left_column,   -- vector column of left table
  right_table,   -- build table S
  right_column,  -- vector column of right table
  k =>,          -- result size for top-k
  eps =>,        -- distance bound for threshold
  metric => ['l2' | 'cosine' | 'ip'],
  join_mode => ['global' | 'per-row' | 'threshold'],
  search_mode => ['exact' | 'approx'],
  -- optional: how the join is executed
  algorithm => ['nested_loop' | 'partitioned' | 'index'],
  partition_function => ['kmeans'], -- partitioned
  n_partitions =>, -- partitioned: partitions
  n_probes =>,     -- partitioned: partitions per probe row
  index =>         -- index: an existing vector index
)
\end{lstlisting}
    \end{tcolorbox}
    \captionsetup{textfont=normalfont}
    \caption{\textbf{Table function definition for vector join.}}
    \label{tab:tvf-signature}
\end{table}

%% file: sections/4-exactjoin.tex
\section{Exact Vector Join}\label{sec:exact-join}

\begin{table}[t]
    \centering\small
    \setlength{\tabcolsep}{3pt}
    \begin{tabular}{@{}p{0.17\columnwidth}p{0.43\columnwidth}p{0.33\columnwidth}@{}}
        \toprule
        \raggedright Relational join & \raggedright Vector counterpart & \raggedright Examples \tabularnewline
        \midrule
        \rowcolor{black!6}\raggedright Block nested loop join & \raggedright Compare every probe batch with every build batch & \raggedright Sirius exact join (\S\ref{sec:exact-join}), Databricks \texttt{NEAREST BY}~\cite{DatabricksNearestByJoinBlog26}, DuckDB \texttt{vss\_join}~\cite{DuckDBVSS} \tabularnewline
        \raggedright Index nested loop join (INLJ) & \raggedright \rev{Probe rows search a prebuilt vector index} & \raggedright Index search in Faiss~\cite{JohnsonFaissGPU21} and NVIDIA cuVS~\cite{NvidiaCuVS26}, DuckDB HNSW join~\cite{DuckDBVSSBlog24}, MaxVec~\cite{MaxVec26} \tabularnewline
        \rowcolor{black!6}\raggedright Partitioned hash join & \raggedright Co-partition both inputs using $k$-means; a probe row goes to several nearest partitions & \raggedright Sirius approximate join (\S\ref{sec:approx-join}), SemDeDup~\cite{AbbasSemDeDup23} \tabularnewline
        \bottomrule
    \end{tabular}
    \caption{Relational joins and their vector counterparts.}
    \label{tab:join-analogy}
\end{table}

The join kernel introduced in Section~\ref{subsec:join-kernel} requires the input tables to fit in GPU memory, but database tables are often large and do not fit. 
Relational databases have been facing the same problem and addressed it using various join algorithms listed in Table~\ref{tab:join-analogy}. We observe that each of these algorithms has a vector counterpart.

In this section, we focus on vector joins that return the exact answer and thereby investigate the \textit{block nested loop join} variant of it. \textit{Index nested loop join} (INLJ) and \textit{partitioned hash join} will be discussed in Section~\ref{sec:approx-join} as approximate join algorithms. 
Section~\ref{subsec:exact-bnlj} explains how our block nested loop join works for vector data, with join kernel as a building block. Section~\ref{subsec:exact-bound} describes a performance optimization that reduces the join kernel output size by progressively tightening the threshold bound for top-$k$ queries. 

\subsection{Block Nested Loop Join}\label{subsec:exact-bnlj}

Sirius divides all input data into \textit{data batches} that are small enough to fit in GPU memory (e.g., a few GBs in size), and processes a batch at a time. For vector data, this means both probe and build tables are already partitioned in batches. 

To run block nested loop join between $R$ and $S$, for each probe batch $R_i$ in table $R$, we will call the join kernel for $R_i$ and every build batch in $S$, namely, $S_1, S_2, \ldots$ in order. %
The calls for one probe batch run in sequence because, in a top-$k$ join, each call filters with the bounds that the earlier calls have produced (Section~\ref{subsec:exact-bound}).
Join kernels over different probe batches are independent and do not wait for each other.

After the individual join kernel calls, Sirius will combine the outputs of each join kernel to produce the final results. Note that a similar reduction operation that merges outputs also exists in vector search and is often referred to as sharding or hash partitioning. 
How the outputs are combined depends on the join mode. For a threshold join, all kernels' outputs are simply concatenated to form the final result without further processing. For a per-row top-$k$ join, an extra per-row top-$k$ operator is conducted on the combined outputs of the join kernels, so only the actual top-$k$ vector pairs are in the final result. 
A global top-$k$ join is similar to per-row top-$k$ join: an extra global top-$k$ operator is conducted on the combined outputs of join kernels to produce the final result. 

\subsection{Tightening Bound Across Join Kernels}\label{subsec:exact-bound}

The join kernel presented in Section~\ref{subsec:join-kernel} takes a per-row threshold array $L$ as input. For a per-row or global top-$k$ join, $L$ enables an optimization where unqualified rows don't need to be returned by a join kernel, minimizing the size of intermediate data and the overhead of combining kernels' outputs. 
As more and more join kernels are executed, the system has increasingly accurate information about the bound for per-row or global top-$k$, therefore, the values in $L$ can be tightened as progress is made, allowing more and more kernel outputs to be filtered. 

In Sirius, we conduct bound tightening in two phases: A seed phase, and a tightening phase. 

\paragraph{Seeding}
No bound is known before the first build rows are read, so the first join kernel runs with $L_r=\infty$.
Without a bound the kernel filters nothing: it returns the distance of every pair of its input tables, which can be an expensive operation. 
Therefore, the first join kernel inputs should be as small as possible. 
It needs at least $k$ build rows to give every probe row a $k$-th smallest distance, and Sirius uses a small multiple of $k$.

\paragraph{Tightening}
After the first join kernel every probe row has a threshold bound, and the bound can only improve as more build rows are scanned.
Updating it often keeps the filter tight, but each update has a cost: it selects the $k$-th smallest distance of every probe row, and it waits for the kernel calls already issued.
Less frequent updates can reduce the cost, but the filter then runs with an outdated bound and lets more pairs pass.
To balance the cost of bound updating and its filtering power, Sirius updates the bound with exponentially increasing number of scanned rows. Namely, if the last update happened after scanning $t$ build rows in total, the next update will happen after scanning another $t$ rows. The intuition is that a bound computed from $t$ build rows %
lets about $k$ of the next $t$ rows pass for each probe row. Every interval therefore returns about $k$ pairs, and a scan of $n$ build rows needs only about $\log_2 n$ updates.

%% file: sections/5-approx.tex
\section{Approximate Vector Join}\label{sec:approx-join}

The exact vector join performs well when the input tables are small. However, as the input tables scale in size, the computation complexity becomes quadratic to the table size and fails to scale. A relational database has avoided the same quadratic cost by replacing a block nested-loop join (BNLJ) with an \textit{index nested-loop join} (INLJ) or a \textit{partitioned join} (Table~\ref{tab:join-analogy}), such as the GRACE hash join~\cite{KitsuregawaGrace83}. We will discuss both implementations with more focus on the partitioned join variant. Since existing vector indexes and partitioning algorithms are both approximate, these two variants of vector joins are classified as approximate vector joins. 

\subsection{Index Nested Loop Join}\label{subsec:index-vector-join}

Similar to a conventional INLJ, an INLJ over vectors requires an ANN index on the build table $S$. Then the probe table $R$ is scanned and for each row or batch of rows in $R$, the ANN index is searched to find the top-$k$ similarity matches. This is how a batch index search is commonly implemented in existing databases~\cite{DuckDBVSSBlog24, SQLServerVectorSearchFn}.

An INLJ works well when a suitable index already exists. However, in complex analytical queries, a vector join's input may be intermediate results produced by previous operators, which cannot have a pre-built index. Even if the input vector column comes from a scan of an input table, the scan may come with other filters (potentially on other columns of the same table), such that the index becomes difficult to use~\cite{PatelACORN24, GollapudiFilteredDiskANN23, WangMilvus21, ZhangVBase23}.

The same debate has existed between conventional OLTP and OLAP databases. While OLTP databases use pre-built indexes extensively, modern OLAP engines rarely use such indexes---they often do not help in complex OLAP queries but introduce storage and maintenance overhead, especially as the data scales. Instead, modern OLAP engines commonly use partitioned hash join, which essentially builds hash indexes during query execution, instead of pre-building and reusing indexes across queries. Given that vector join targets OLAP- instead of OLTP-shape queries, we follow the same observation and design a partition-based vector join algorithm in Section~\ref{subsec:partition-join}. 

\subsection{Partition-Based Vector Join} \label{subsec:partition-join}

In a conventional database, a partitioned join, such as GRACE hash join, will partition both input tables on the join key using the same partition function, such that only rows that map to the same partition need to be joined. 
In a vector join, however, rows match by similarity instead of equality, so the partition function must place similar vectors in the same partition, and it becomes approximate: two nearby vectors can still fall into different partitions. Sirius uses \textit{$k$-means clustering} as its partition function, as the inverted-file (IVF) index does in vector search~\cite{JegouPQ11}. The join relies only on the partition function mapping a vector to its nearest partitions, so another clustering algorithm could take the place of $k$-means. In the rest of this section, we explain how Sirius partitions the build and probe tables, and how it conducts vector join within each partition. 

\input{hash-vs-approx}

\paragraph{Compute the centroids}
The first step is to calculate the $k$-means \textit{centroids} (i.e., the average of  vectors in each cluster) using the build table. 
The NVIDIA cuVS library supports efficient $k$-means and Sirius takes a sample of the build table that fits in GPU memory to calculate the centroids. For $n$ vectors in the build table and $C$ clusters, Sirius reads a strided sample of $\min(256*C, n)$ rows from the build table, or fewer if GPU memory is insufficient, and runs the balanced $k$-means of NVIDIA cuVS on it~\cite{ParkUMAP26}.
Balanced $k$-means keeps the partitions similar in size, so that no single partition dominates the join time.
Training on a sample is a common practice in $k$-means: A general rule of thumb is to use 256 training vectors per centroid~\cite{FaissWikiGuidelines} with minimal impact to quality.

A key parameter to determine is the number of partitions $C$. 
A larger $C$ makes the partitioning more expensive, since every build row and every probe row is compared with more centroids, but it makes each in-partition join smaller.
General guidelines for IVF indexes set $C$ proportional to $\sqrt{n}$, and a general recommendation for $C$ usually lies somewhere between $4\sqrt{n}$ and $16\sqrt{n}$~\cite{FaissWikiGuidelines}.
These guidelines assume an index that is built once and searched many times, so the time to build it is not counted.
In a join, however, the query that creates the partitions also pays for them: its runtime is the partitioning time plus the join time, and only the latter grows with the number of probe rows.
With few probe rows, the partitioning time dominates and a small $C$ is best; with many probe rows, the join time dominates and a larger $C$ pays off (Section~\ref{subsec:eval-approx} shows the same effect for an IVF index).
The best $C$ thus depends on the sizes of both tables, and it changes from query to query.
Sirius therefore chooses $C$ with a \emph{cost model}: it predicts the build and join time for a range of candidate counts around $\sqrt{n}$ and picks the $C$ with the smallest total.
The cost model only provides the default: a user can set $C$ directly through the parameter \texttt{vector\_join\_clusters}.

\paragraph{Partition the build table}
Let $\mathcal{C}$ denote the set of the $C$ centroids. Each build row is assigned to the partition of its nearest centroid.
This assignment is itself a vector join, a per-row top-1 join $S \mathbin{\bowtie_{k=1}^{\forall}} \mathcal{C}$, and Sirius runs it with the join kernel, one build batch at a time. After this vector join, each build vector is assigned to a single cluster. 
Note that in principle, an approximate join kernel, $S \mathbin{\widetilde{\bowtie}_{k=1}^{\forall}} \mathcal{C}$, could potentially perform the partitioning faster; we leave it to future work since this paper focuses on the exact join kernel.

\paragraph{Co-partition the probe table} 
After the build table is partitioned, Sirius co-partitions the probe table with the same centroids $\mathcal{C}$.
In a hash join, a probe row maps to a single partition following the partition function. 
In a vector join, however, a probe row may be close to multiple centroids and mapping it to a single partition will hurt recall. 
Therefore, we map each probe row to a $n_p$ closest centroids and the corresponding clusters (Figure~\ref{fig:hash-vs-approx}b).
We use the same $n_p$ for all probe rows of a join. A larger $n_p$ compares each probe row with more partitions, which raises the result quality but increases runtime.
The $n_p$ that reaches a given recall, however, depends on $C$: with more partitions, each partition covers a smaller region, and a probe row must visit more of them to find its neighbors.
Since Sirius chooses $C$ itself, a fixed $n_p$ would give a different recall whenever the cost model picks a different $C$.
We observe that the recall stays about the same when $n_p$ grows in proportion to $\sqrt{C}$.
Sirius therefore asks the user for a single quality parameter $\alpha$ (\texttt{vector\_join\_probes} in native SQL, \texttt{n\_probes} in the table function API) and sets $n_p = \lceil \alpha\sqrt{C}\, \rceil$.
The user thus controls the tradeoff between recall and runtime with one parameter, and does not have to find a matching pair of $C$ and $n_p$.
When the user sets $C$ directly, the parameter is $n_p$ itself.

Note that if $n_p=C$, every probe row is joined with every partition; since the in-partition join is exact, the approximate join then returns the exact answer.

Similar to partitioning the build table, co-partitioning the probe table is also a vector join, a per-row top-$n_p$ join, $R \mathbin{\bowtie_{k=n_p}^{\forall}} \mathcal{C}$, and we use our join kernel to implement it. After the co-partitioning operation, each probe row exists in multiple probe partitions.
Sirius does not copy a probe row $n_p$ times for this.
It records the assignment as (probe row, partition) pairs, sorts the pairs by partition on the GPU, and gathers the probe rows of a partition only when it is joined.

\paragraph{In-partition join} %

After both build and probe tables are partitioned, Sirius conducts a vector join for the corresponding partitions of the two tables. The in-partition join is the exact join from Section~\ref{sec:exact-join}: 
a single kernel call if the partition fits in GPU memory, and a block nested loop join over its batches otherwise (Section~\ref{subsec:exact-bnlj}). Since the in-partition join uses the same join kernel, its optimizations, such as bound tightening (Section~\ref{subsec:exact-bound}), carry over to the approximate join. We leave the exploration of other in-partition join algorithms to future work.

A probe row is assigned to $n_p$ partitions, so its matches come from $n_p$ in-partition joins.
Sirius combines them as the exact join combines the outputs of its kernel calls (Section~\ref{subsec:exact-bnlj}): outputs are concatenated for a threshold join, and a top-$k$ is applied to the outputs for a top-$k$ join, using the GPU top-$k$ selection of RAPIDS cuDF~\cite{NvidiaCuDF26}.
No pair has to be removed as a duplicate, because each build row belongs to exactly one partition.

%% file: hash-vs-approx.tex
\begin{figure}[t]
  \centering
  \definecolor{vjR}{HTML}{3B6FB6}
  \definecolor{vjS}{HTML}{E07B39}
  \resizebox{\columnwidth}{!}{%
  \begin{tikzpicture}[
      font=\scriptsize\sffamily,
      sideS/.style={draw=vjS!80!black, fill=vjS!12, rounded corners=2pt, minimum width=3.6cm, minimum height=0.6cm, align=center, inner sep=1.5pt},
      sideR/.style={draw=vjR!80!black, fill=vjR!12, rounded corners=2pt, minimum width=3.6cm, minimum height=0.6cm, align=center, inner sep=1.5pt},
      bktS/.style={draw=vjS!80!black, fill=vjS!6, rounded corners=1.5pt, minimum width=0.72cm, minimum height=0.56cm, inner sep=0pt},
      bktR/.style={draw=vjR!80!black, fill=vjR!6, rounded corners=1.5pt, minimum width=0.72cm, minimum height=0.56cm, inner sep=0pt},
      prow/.style={circle, draw=vjR!80!black, fill=vjR!15, minimum size=0.36cm, inner sep=0pt, font=\tiny\sffamily},
      build/.style={-{Latex[length=1.3mm]}, vjS!70!black, line width=0.5pt},
      probe/.style={-{Latex[length=1.3mm]}, vjR!85!black, line width=0.5pt},
      jn/.style={font=\footnotesize, text=black!75},
      note/.style={font=\tiny\sffamily, align=center, text=black!75},
      ttl/.style={font=\footnotesize\sffamily\bfseries},
      idx/.style={font=\tiny\sffamily, text=black!60, anchor=north west, inner sep=1pt},
    ]
    \begin{scope}
      \node[ttl] at (1.35,3.55) {(a) partitioned hash join};
      \node[sideS] (S) at (1.35,2.95) {build side $S$\\[-1pt]{\tiny partitioned by $h(\mathit{key})$}};
      \foreach \i/\x in {1/0,2/0.9,3/1.8,4/2.7} {
        \node[bktS] (a\i) at (\x,1.85) {};
        \node[idx] at (a\i.north west) {\i};
        \draw[build] (S.south -| a\i.north) -- (a\i.north);
        \node[jn] at (\x,1.2) {$\bowtie$};
        \node[bktR] (p\i) at (\x,0.55) {};
        \node[idx] at (p\i.north west) {\i};
      }
      \node[prow] at (0.95,0.5) {$r_1$};
      \node[prow] at (2.75,0.5) {$r_2$};
      \node[sideR] (R) at (1.35,-0.55) {probe side $R$\\[-1pt]{\tiny partitioned by $h(\mathit{key})$}};
      \foreach \i in {1,2,3,4} { \draw[probe] (R.north -| p\i.south) -- (p\i.south); }
      \node[note] at (1.35,-1.25) {partition $i$ joined with partition $i$;\\a probe row is in one partition};
    \end{scope}
    \begin{scope}[xshift=4.3cm]
      \node[ttl] at (1.35,3.55) {(b) approximate vector join};
      \node[sideS] (T) at (1.35,2.95) {build side $S$\\[-1pt]{\tiny partitioned by nearest centroid (k-means)}};
      \foreach \i/\x in {1/0,2/0.9,3/1.8,4/2.7} {
        \node[bktS] (b\i) at (\x,1.85) {};
        \foreach \dx/\dy in {-0.2/0.12,-0.05/-0.14,0.12/0.09,0.22/-0.11,0.02/0.18,-0.22/-0.05}
          \fill[vjS!75!black] ([xshift=\dx cm, yshift=\dy cm]b\i.center) circle (0.6pt);
        \node[font=\scriptsize, text=black] at (b\i.center) {$\times$};
        \node[idx] at (b\i.north west) {\i};
        \draw[build] (T.south -| b\i.north) -- (b\i.north);
        \node[jn] at (\x,1.2) {$\bowtie$};
        \node[bktR] (q\i) at (\x,0.55) {};
        \node[idx] at (q\i.north west) {\i};
      }
      \node[prow] at (0.05,0.5) {$r_1$};
      \node[prow] at (0.75,0.5) {$r_1$};
      \node[prow] at (1.05,0.5) {$r_2$};
      \node[prow] at (1.85,0.5) {$r_2$};
      \node[sideR] (Q) at (1.35,-0.55) {probe side $R$\\[-1pt]{\tiny each row in its $n_p$ nearest partitions ($n_p{=}2$)}};
      \foreach \i in {1,2,3,4} { \draw[probe] (Q.north -| q\i.south) -- (q\i.south); }
      \node[note] at (1.35,-1.25) {slice $i$ = the probe rows routed to partition $i$;\\a probe row is in $n_p$ slices};
    \end{scope}
  \end{tikzpicture}}
  \caption{Partitioned hash join vs. approximate vector join---\normalfont{A probe row goes to its $n_p$ nearest clusters.}}
  \label{fig:hash-vs-approx}
\end{figure}
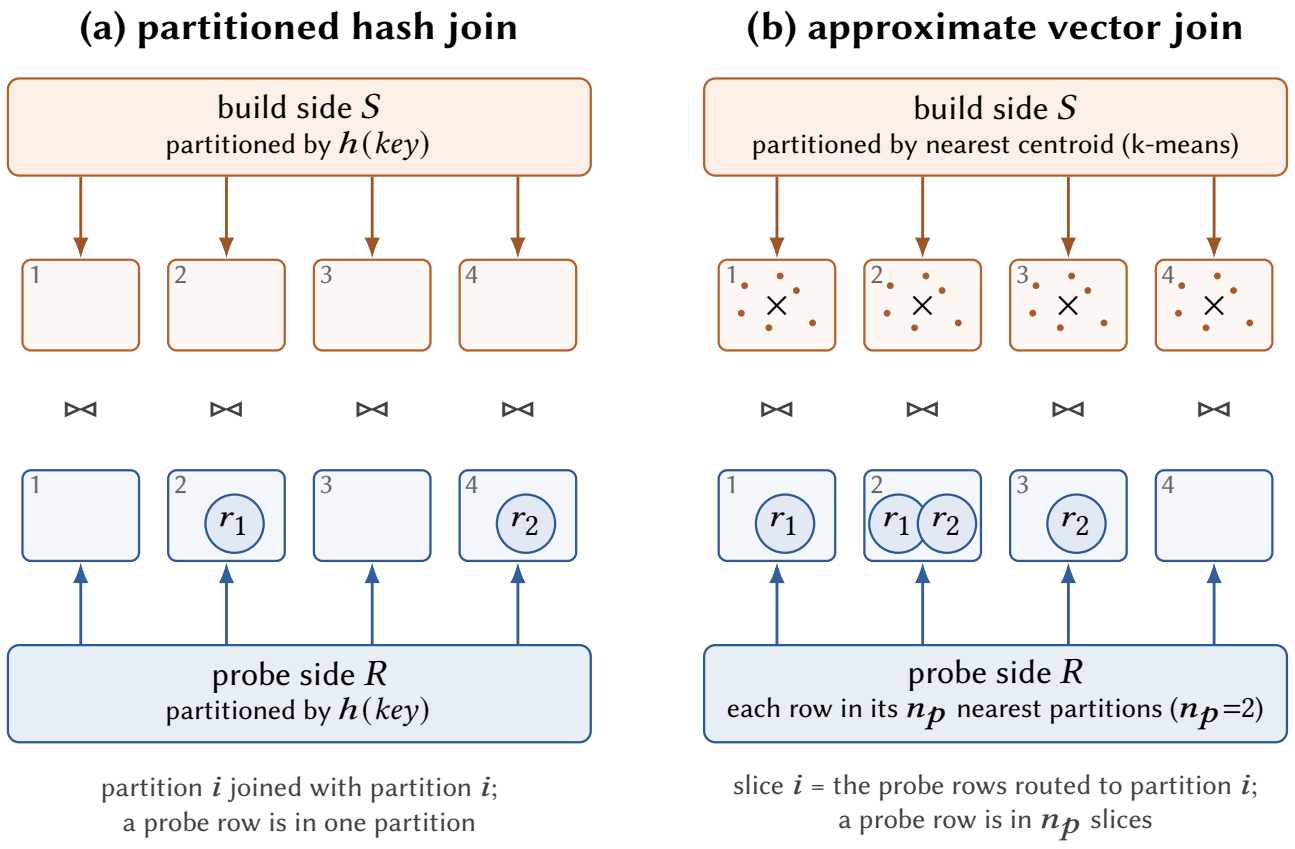

%% file: sections/6-eval.tex
\section{Evaluation}\label{sec:evaluation}

This section evaluates the performance of vector join. We will evaluate the standalone operators---the exact and approximate join in CPU and GPU (Section~\ref{subsec:eval-exact} and Section~\ref{subsec:eval-approx}), the optimizations to the join kernel on top of NVIDIA cuVS %
(Section~\ref{subsec:eval-kernel}), and vector joins in complex SQL queries (Section~\ref{subsec:eval-sql}).

\subsection{Setup}\label{subsec:eval-setup}

\begin{table}[t]
\centering\small
\setlength{\tabcolsep}{2pt}
\begin{tabular}{@{}lrrrll@{}}
\toprule
Dataset & Rows $\times$ Dim & Size & Probe rows & Location & Used in \\
\midrule
3-large-1024 & 900k $\times$ 1,024 & 3.7\,GB & 100k & GPU & \S\ref{subsec:eval-exact}, \S\ref{subsec:eval-kernel} \\
3-large-3072 & 900k $\times$ 3,072 & 11\,GB & 100k & GPU & \S\ref{subsec:eval-exact} \\
MS MARCO-1M & 1M $\times$ 1,024 & 4.1\,GB & 1--1M & GPU & \S\ref{subsec:eval-exact} \\
MS MARCO-10M & 10M $\times$ 1,024 & 41\,GB & 10k--10M & host & \S\ref{subsec:eval-exact}, \S\ref{subsec:eval-approx} \\
OpenAI C4 & 5M $\times$ 1,536 & 31\,GB & 1k & host & \S\ref{subsec:eval-exact} \\
Vec-H reviews & 2.4M $\times$ 1024 & 9.8\,GB & statement & GPU & \S\ref{subsec:eval-sql} \\
Vec-H images & 197k $\times$ 1152 & 0.9\,GB & statement & GPU & \S\ref{subsec:eval-sql} \\
\bottomrule
\end{tabular}
\caption{Datasets---\normalfont{FP32 vectors. Location: where each dataset starts.}}
\label{tab:datasets}
\end{table}

\paragraph{Datasets}
Table~\ref{tab:datasets} lists the datasets. All of them are embeddings produced by modern text and image models, with 1,024 to 3,072 dimensions.
The first five datasets are used to evaluate standalone vector joins.
3-large-1024 and 3-large-3072 embed the same DBpedia entities with OpenAI's text-embedding-3-large model~\cite{QdrantDBpedia3L, OpenAIEmbedding3} at 1,024 and 3,072 dimensions, respectively. 
MS MARCO contains Cohere embed-v3 embeddings of web passages~\cite{CohereMsmarcoV21, BajajMSMARCO16}; this dataset is large enough to vary the size of both sides of the join.
We use its first 1M (fit in GPU) or 10M (larger than GPU memory) rows as the build side.
The probe side is taken from the remaining rows and grows from 1 to 10M rows.
OpenAI C4 is a public benchmark from VectorDBBench~\cite{VectorDBBench} with published queries and ground truth.

The remaining two datasets come from Vec-H~\cite{MaxVec26}, which provides SQL queries that mix vector joins with relational operators.

\paragraph{Baselines}
For the standalone exact join (Section~\ref{subsec:eval-exact}), we compare Sirius on the GPU with Faiss (with MKL) and DuckDB 2.0 on the CPU, both using all 24 cores.
For the standalone approximate join (Section~\ref{subsec:eval-approx}), we compare the partition-based join with an index nested loop join (INLJ) over an IVF-SQ index~\cite{NvidiaCuVS26}, as a representative GPU vector index; we also compare against DuckDB's HNSW index on the CPU~\cite{DuckDBVSSBlog24}.
For the join kernel (Section~\ref{subsec:eval-kernel}), we explain how the proposed optimizations improve performance over the existing GEMM-based brute-force search in NVIDIA cuVS. Our join and the INLJ implementations all run on NVIDIA cuVS 26.08. %
For complex SQL queries, %
we evaluate against DuckDB and MaxVec~\cite{MaxVec26}, a CPU-GPU engine for SQL with vector search. 

\paragraph{Methodology}
All experiments run on an NVIDIA RTX A5000 GPU (24\,GB, capped at 200\,W) 
and 24 cores of an AMD Ryzen Threadripper PRO 3975WX with 240\,GB of host memory.
Unless stated otherwise, a vector join is per-row top-10 under the L2 distance metric. 
Recall is recall@10 against the exact answer. 
Sirius chooses between FP16 and INT8 vectors for each join automatically (Section~\ref{subsec:exact-codes}).
Sirius and the exact-search libraries are run three times and we report the median; for an INLJ we report its fastest run after a warm-up, and DuckDB's exact join is timed once.
To achieve better performance on DuckDB, we have tuned its row group size from the default 122,880 rows to 8,192 rows, as each vector row is much bigger in size. %
We report only hot run numbers for Sirius and for every baseline: each system starts with the data in host memory, so the time to load it from cold storage is excluded.

\subsection{Exact Vector Join}\label{subsec:eval-exact}

\input{figs-eval/fig_exact_probesweep}

This section compares the Sirius exact join on the GPU with exhaustive search of Faiss-CPU and the SQL join of DuckDB as baselines. Note that we do not use NVIDIA cuVS as a baseline in this subsection since it is the building block of our vector join---when data fits in GPU memory, the performance is identical. We evaluate the join kernel improvements to NVIDIA cuVS separately in Section~\ref{subsec:eval-kernel}.

\paragraph{Varying the probe table size}
Figure~\ref{fig:exact-probesweep} evaluates exact vector joins using the MS MARCO-1M dataset as the build table and sweeping the probe table from 1 to 1M probe rows. Since the build table is fixed, the number of probe rows determines how many distances the join computes, so the sweep shows how the speedup changes as the join becomes more compute intensive.

With a single probe row, Sirius is 3.9$\times$ faster than Faiss-CPU and 8.3$\times$ faster than DuckDB. The speedup grows steadily as the probe table gets larger: at 10k probe rows, Sirius is 69$\times$ faster than Faiss-CPU and 2,400$\times$ faster than DuckDB.

The speedup of Sirius over Faiss-CPU comes from the higher compute rate of the GPU, in particular of its tensor cores on quantized vectors (Table~\ref{tab:gpu-peaks}).
DuckDB is slower than Faiss-CPU because it computes each distance in a scalar loop, while Faiss calls an optimized matrix multiplication library (Intel MKL). %
A DuckDB with optimized distance computation would approach the performance of Faiss-CPU, but the gap to Sirius would remain.

\input{figs-eval/fig_exact}

\paragraph{Vector join on different datasets}
Figure~\ref{fig:exact} repeats the comparison on the five datasets. The first three datasets can fit in GPU memory, while the latter two can fit only in host memory. Their probe tables have between 1k and 100k rows, as labeled in the figure. 
Sirius is the fastest on every dataset: 10--91$\times$ faster than Faiss-CPU and 400--7,400$\times$ faster than DuckDB.
The performance advantage of Sirius is smallest on the C4 dataset, where quantizing the 5M build rows takes most of the time and the probe table has only 1k rows; we see the largest speedup on 3-large with 100k probe rows.

\input{figs-eval/fig_scale}

\paragraph{Sensitivity study: build table size and the number of neighbors}
Figure~\ref{fig:scale} varies another two key parameters of exact join on the MS MARCO dataset.
In Figure~\ref{fig:scale}(a), we grow the build table from 1M to 10M rows. 
Sirius stays 33--69$\times$ faster than Faiss-CPU as the build table grows, including at 10M rows, where the build table is larger than GPU memory.
Figure~\ref{fig:scale}(b) sweeps $k$ of the per-row top-$k$ join from 1 to 1,000, %
where Sirius is 28--69$\times$ faster than Faiss-CPU. 

\subsection{Approximate Join}\label{subsec:eval-approx}

\input{figs-eval/fig_buildsearch}
\input{figs-eval/tab_buildjoin}

This section compares different implementations of the approximate join, all of which can run inside Sirius. We compare the partitioned join (Section~\ref{subsec:partition-join}) with index nested loop joins (INLJs, Section~\ref{subsec:index-vector-join}) over a GPU vector index, IVF-SQ, and over DuckDB's HNSW index on the CPU. The partitioned join trades off recall to skip most distance computations, and it builds its partitions during query execution.
We conduct the comparison in two different settings: (1) when the index already exists before the join and (2) the index is created during the join .
For IVF-SQ, we sweep both the build and the search parameters over the default parameter grid of cuVS Bench, the benchmarking tool of NVIDIA cuVS~\cite{CuVSBench}: 1,024 to 32,768 lists, and 1 to 1,000 lists probed per row. For each probe table size and each target recall, we report the grid point with the lowest total time that reaches the recall. The partitioned join picks its number of partitions with the Sirius cost model, and its number of probed partitions to reach the recall.

\paragraph{Build and probe time}
Figure~\ref{fig:buildsearch} joins MS MARCO-10M at recall 0.90 with 10k, 1M, and 10M probe rows, and Table~\ref{tab:buildjoin} shows the runtime breakdown into build phase and probe phase for each bar in Figure~\ref{fig:buildsearch}. 
In the build phase, an INLJ constructs its index, the partitioned join partitions the build table with $k$-means and quantizes its vectors, and the exact join only quantizes the vectors. When no index exists before the query, which is the common case for the joins that we target (Section~\ref{subsec:index-vector-join}), a method pays both phases. The partitioned join then has the lowest total time at every probe table size, by 3.0$\times$ at 10k probe rows and 13--18$\times$ from 1M probe rows on compared to INLJ. With few probe rows, IVF-SQ does best with few lists, which are cheap to build (6.6\,s); with many probe rows it needs many lists to keep its probe phase short, and its build then takes 101\,s. The probe phase of the partitioned join is at least 12$\times$ faster at every probe table size. The exact join is close to the partitioned join at 10k probe rows, but it does not scale and is 14$\times$ slower at 1M probe rows.

When an index on the build table already exists, an INLJ pays only its probe phase. A pre-built IVF-SQ index with many lists is then the better choice for small probe tables (it probes 10k rows in 1.4\,s, against 3.6\,s for the partitioned join in total), but from 1M probe rows on its probe phase alone takes longer than the partitioned join in total.

\input{figs-eval/fig_frontier1m}

\paragraph{Runtime vs. recall tradeoff}
Figure~\ref{fig:frontier1m} shows the tradeoff between query runtime and recall when joining MS MARCO-10M with 1M probe rows.
The partitioned join is the fastest at every recall level from 0.90 to 0.995.
It is 18$\times$ faster than the INLJ with IVF-SQ at recall 0.90, and the gap widens to 57$\times$ at recall 0.98.
Neither index join reaches recall 0.99 in our runs: the IVF-SQ search at that recall is projected to take over 30 minutes, and DuckDB's HNSW join stops at 0.988.

\input{figs-eval/fig_ooc}

\paragraph{Limited GPU memory}\label{subsec:eval-memory}

A database must be able to run a join even when the data does not fit in GPU memory.
Figure~\ref{fig:ooc} shows the runtime at recall 0.90 on MS MARCO-10M when we limit GPU memory to 8\,GB, 4\,GB, and 2\,GB, compared with the full GPU memory.
For the partitioned and exact joins, the limit applies to the Sirius GPU memory pool. %
The partitioned join processes one partition at a time, so its runtime stays about the same down to 4\,GB and is less than 2$\times$ higher at 2\,GB.
The exact join is barely affected since it is compute bound and requires little GPU memory footprint.
The INLJ with IVF-SQ, in contrast, fails under every limit, since its index alone takes 10\,GB and must stay in GPU memory for the algorithm to work. 

\subsection{Join Kernel Design}\label{subsec:eval-kernel}

In our current implementation, the exact and approximate joins use the same join kernel (Section~\ref{subsec:join-kernel}).
Figure~\ref{fig:ablation} shows how the two design choices affect performance: (1) quantized vectors with a fused filter, and (2) tightening the threshold bound across join kernels. 
Both experiments run the exact join from Figure~\ref{fig:exact} on the 3-large-1024 dataset, with 100k probe rows, 900k build rows, and $k=10$. The second experiment uses FP16 quantized vectors.
We report the runtime of the whole join rather than a single kernel call, so the numbers include quantizing both tables, all kernel calls, and recomputing the distances of the surviving pairs in FP32.

\input{figs-eval/fig_ablation}

\paragraph{Quantized vectors and the fused filter}\label{subsec:eval-ablations}

The first bar of Figure~\ref{fig:ablation}(a) is using the existing GEMM-based brute-force search in NVIDIA cuVS as the join kernel, which takes 19.1\,s.
It computes all distances with an FP32 GEMM, writes them to GPU memory, and then reads them back to select the $k$ smallest for each probe row.
The second bar keeps the FP32 GEMM but replaces the top-$k$ selection with per-row threshold, applied as a separate step after the GEMM.
This change alone does not affect the runtime.
Next, we quantize the vectors and keep the filter as a separate step.
FP16 vectors make the join 5.3$\times$ faster, and INT8 vectors make the join 6.2$\times$ faster.
The FP16 speedup is larger than the 4$\times$ gap in Table~\ref{tab:gpu-peaks} because under our 200\,W power cap, the tensor-core kernel runs at a higher clock and closer to its peak than the FP32 GEMM.
Finally, we fuse the filter into the GEMM kernel: each tile of distances is compared with the thresholds while it is still in registers, so only the pairs that pass the filter are written to GPU memory.
This brings the speedup to 7.2$\times$ with FP16 vectors and 9.7$\times$ with INT8 vectors.

\paragraph{Updating the bound}
Sirius updates the per-row threshold bound with an interval that doubles after each update (Section~\ref{subsec:exact-bound}).
Figure~\ref{fig:ablation}(b) compares this schedule with updating the bound at a fixed interval, from every 256 build rows to never.
With a fixed interval, the runtime depends heavily on the interval length.
If the interval is too short, the join spends too much time updating the bound; if it is too long, the bound stays loose and too many pairs pass the filter.
At both extremes, the join is more than 2$\times$ slower than with the Sirius schedule.
Even the best fixed interval (4k build rows) is 1.11$\times$ slower than the Sirius schedule. %

\subsection{Vector Join in Complex SQL Queries}\label{subsec:eval-sql}

\input{figs-eval/fig_sql}

Sirius is a GPU-native SQL engine, and the vector join is one of its operators, so a query can mix relational and vector join operators and still run entirely on the GPU. Figure~\ref{fig:sql} evaluates eight such queries over Vec-H~\cite{MaxVec26}, a benchmark that adds embeddings of product reviews and images to TPC-H. We use the original dataset and implement eight queries that combine threshold, per-row top-$k$, and global top-$k$ joins with relational filters and aggregations (Appendix~\ref{app:vech}).

We compare Sirius with three baselines: (1) DuckDB 2.0 on 24 CPU threads; (2) MaxVec~\cite{MaxVec26}, a CPU-GPU engine for SQL with vector search from the authors of Vec-H; and (3) a DuckDB-cuVS pipeline that we built manually, in which DuckDB runs the relational work, exports the vectors to NVIDIA cuVS for vector processing, and reads the result back for further processing. Every system runs the exact join.

Sirius is the fastest on all eight queries, and it runs every one entirely on the GPU. The DuckDB-cuVS pipeline is 4.4--7.2$\times$ slower on the queries it can run, even though we do not include the time to copy the vectors from DuckDB to NVIDIA cuVS or the index build time. MaxVec runs only two of the eight queries on the GPU, because it has no GPU threshold join and no ungrouped aggregation; on those two it is 4.2--4.6$\times$ slower than Sirius. On four other queries, MaxVec runs them on CPU, and they are 5.8--87$\times$ slower than Sirius.

DuckDB on the CPU is 48--2,600$\times$ slower than Sirius; the two largest values in the figure are estimated from a sample due to timeout. This is the gap that Section~\ref{subsec:why-gpu} anticipates: a vector join is compute bound, %
which DuckDB evaluates one pair at a time on the CPU and Sirius runs  GEMMs on the tensor cores. The gap is therefore largest on J1 and J3, which compare the most pairs of vectors (39 billion and 226 billion).

%% file: figs-eval/fig_exact_probesweep.tex
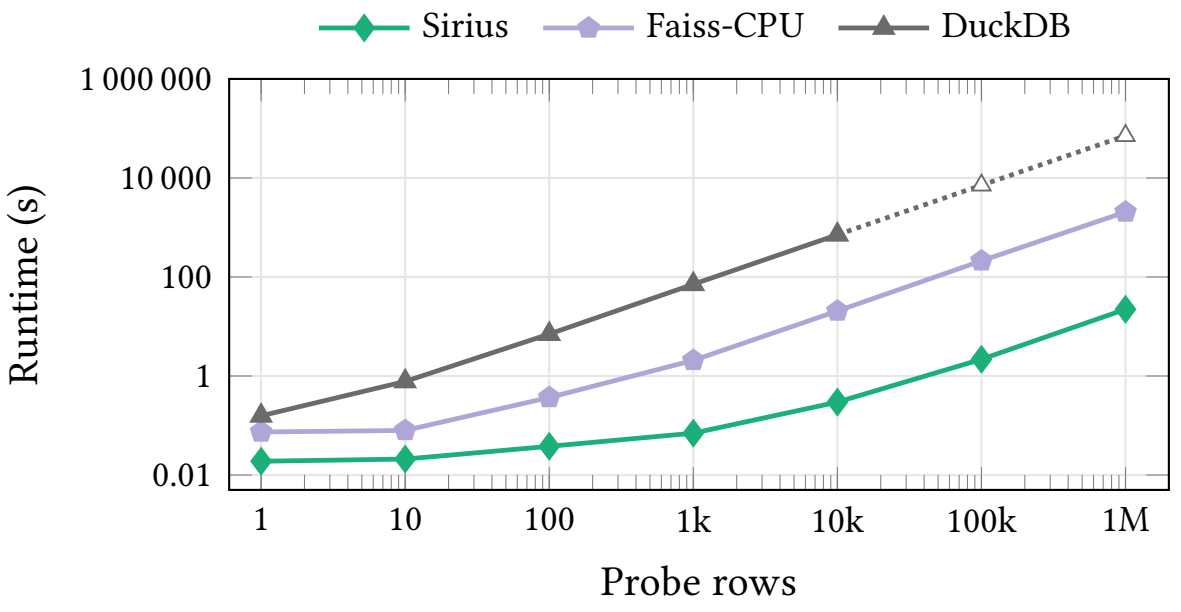
\begin{figure}[t]
\centering
\begin{tikzpicture}
\begin{axis}[vj, xmode=log, ymode=log, width=0.92\columnwidth, height=4.3cm, log ticks with fixed point, tick label style={font=\footnotesize}, label style={font=\small}, every axis plot/.append style={line width=0.9pt}, xmin=0.6, xmax=2e6, xtick={1,10,100,1000,10000,100000,1000000}, xticklabels={1,10,100,1k,10k,100k,1M}, ymin=0.005, ymax=1e6, ytick={0.01,1,100,10000,1000000}, yticklabels={0.01,1,100,10\,000,1\,000\,000}, xlabel={Probe rows}, ylabel={Runtime (s)}, legend columns=3, legend cell align=left, legend style={font=\footnotesize, draw=none, fill=none, at={(0.5,1.03)}, anchor=south, /tikz/every even column/.append style={column sep=4pt}}]
\addplot[color=cApprox, mark=diamond*, mark options={solid, mark size=2pt}] coordinates {(1,0.019) (10,0.021) (100,0.038) (1000,0.070) (10000,0.297) (100000,2.175) (1000000,22.27)};
\addlegendentry{Sirius}
\addplot[color=cFaiss!45!white, mark=pentagon*, mark options={solid, mark size=1.7pt}] coordinates {(1,0.074) (10,0.0795) (100,0.368) (1000,2.067) (10000,20.55) (100000,211.8) (1000000,2054)};
\addlegendentry{Faiss-CPU}
\addplot[color=cDuck, mark=triangle*, mark options={solid, mark size=1.7pt}] coordinates {(1,0.157) (10,0.777) (100,7.03) (1000,71.3) (10000,712.7)};
\addlegendentry{DuckDB}
\addplot[color=cDuck, densely dotted, no marks, forget plot] coordinates {(10000,712.7) (100000,7127) (1000000,71270)};
\addplot[color=cDuck, only marks, mark=triangle*, mark options={solid, fill=white, line width=0.35pt}, mark size=2pt, forget plot] coordinates {(100000,7127) (1000000,71270)};
\end{axis}
\end{tikzpicture}
\caption{Exact join on MS MARCO-1M as the probe side grows---\normalfont{Hollow marks for DuckDB are projected.}
}
\label{fig:exact-probesweep}
\end{figure}

%% file: figs-eval/fig_exact.tex
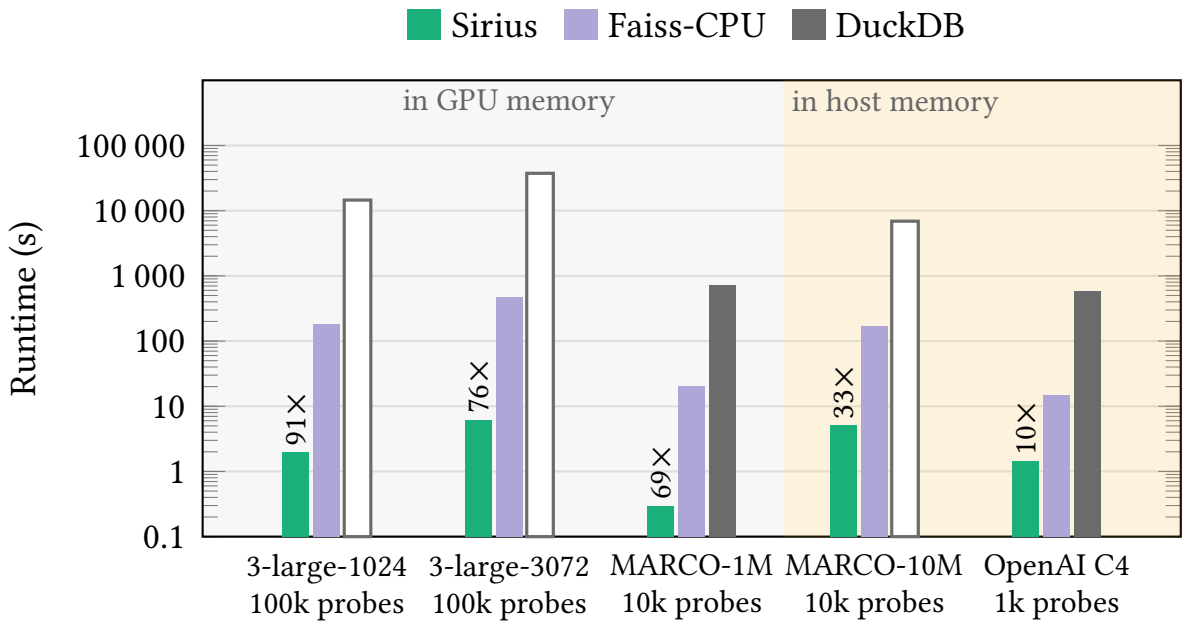
\begin{figure}[t]
\centering
\begin{tikzpicture}
\begin{axis}[vj, ymode=log, log origin y=infty, width=0.95\columnwidth, height=4.6cm, ymin=0.1, ymax=1000000, ytick={0.1,1,10,100,1000,10000,100000}, yticklabels={0.1,1,10,100,1\,000,10\,000,100\,000}, ylabel={Runtime (s)}, ymajorgrids=true, xmajorgrids=false, xtick style={draw=none}, xmin=0, xmax=4, xtick={0,1,2,3,4}, enlarge x limits=0.17, clip=false, xticklabels={{3-large-1024\\100k probes},{3-large-3072\\100k probes},{MARCO-1M\\10k probes},{MARCO-10M\\10k probes},{OpenAI C4\\1k probes}}, xticklabel style={align=center, font=\scriptsize}, legend columns=3, legend cell align=left, legend style={font=\footnotesize, draw=none, fill=none, at={(0.5,1.03)}, anchor=south, /tikz/every even column/.append style={column sep=3pt}}, legend image code/.code={\draw[draw=none, #1] (0cm,-0.08cm) rectangle (0.22cm,0.12cm);}]
\addlegendimage{fill=cApprox}\addlegendentry{Sirius}
\addlegendimage{fill=cFaiss!45!white}\addlegendentry{Faiss-CPU}
\addlegendimage{fill=cDuck}\addlegendentry{DuckDB}
\addplot[draw=none, forget plot] coordinates {(0,1) (1,1) (2,1) (3,1) (4,1)};
\fill[black, fill opacity=0.035] (rel axis cs:0,0) rectangle (axis cs:2.5,1000000);
\fill[cPQ, fill opacity=0.13] (axis cs:2.5,0.1) rectangle (rel axis cs:1,1);
\node[font=\scriptsize, text=black!60, anchor=north, inner sep=1.5pt] at (axis cs:1.0,1000000) {in GPU memory};
\node[font=\scriptsize, text=black!60, anchor=north west, inner sep=1.5pt] at (axis cs:2.5,1000000) {in host memory};
\fill[fill=cApprox] ([xshift=-8.30pt]axis cs:0,0.1) rectangle ([xshift=-3.30pt]axis cs:0,1.976);
\fill[fill=cApprox] ([xshift=-8.30pt]axis cs:1,0.1) rectangle ([xshift=-3.30pt]axis cs:1,6.216);
\fill[fill=cApprox] ([xshift=-8.30pt]axis cs:2,0.1) rectangle ([xshift=-3.30pt]axis cs:2,0.297);
\fill[fill=cApprox] ([xshift=-8.30pt]axis cs:3,0.1) rectangle ([xshift=-3.30pt]axis cs:3,5.085);
\fill[fill=cApprox] ([xshift=-8.30pt]axis cs:4,0.1) rectangle ([xshift=-3.30pt]axis cs:4,1.44);
\fill[fill=cFaiss!45!white] ([xshift=-2.50pt]axis cs:0,0.1) rectangle ([xshift=2.50pt]axis cs:0,179.9);
\fill[fill=cFaiss!45!white] ([xshift=-2.50pt]axis cs:1,0.1) rectangle ([xshift=2.50pt]axis cs:1,470.7);
\fill[fill=cFaiss!45!white] ([xshift=-2.50pt]axis cs:2,0.1) rectangle ([xshift=2.50pt]axis cs:2,20.55);
\fill[fill=cFaiss!45!white] ([xshift=-2.50pt]axis cs:3,0.1) rectangle ([xshift=2.50pt]axis cs:3,170.2);
\fill[fill=cFaiss!45!white] ([xshift=-2.50pt]axis cs:4,0.1) rectangle ([xshift=2.50pt]axis cs:4,14.87);
\fill[fill=white, draw=cDuck, line width=0.6pt] ([xshift=3.30pt]axis cs:0,0.1) rectangle ([xshift=8.30pt]axis cs:0,1.454e+04);
\fill[fill=white, draw=cDuck, line width=0.6pt] ([xshift=3.30pt]axis cs:1,0.1) rectangle ([xshift=8.30pt]axis cs:1,3.746e+04);
\fill[fill=cDuck] ([xshift=3.30pt]axis cs:2,0.1) rectangle ([xshift=8.30pt]axis cs:2,712.7);
\fill[fill=white, draw=cDuck, line width=0.6pt] ([xshift=3.30pt]axis cs:3,0.1) rectangle ([xshift=8.30pt]axis cs:3,6898);
\fill[fill=cDuck] ([xshift=3.30pt]axis cs:4,0.1) rectangle ([xshift=8.30pt]axis cs:4,576.6);
\node[font=\scriptsize, rotate=90, anchor=west, inner sep=1pt] at ([xshift=-5.80pt]axis cs:0,1.976) {91$\times$};
\node[font=\scriptsize, rotate=90, anchor=west, inner sep=1pt] at ([xshift=-5.80pt]axis cs:1,6.216) {76$\times$};
\node[font=\scriptsize, rotate=90, anchor=west, inner sep=1pt] at ([xshift=-5.80pt]axis cs:2,0.297) {69$\times$};
\node[font=\scriptsize, rotate=90, anchor=west, inner sep=1pt] at ([xshift=-5.80pt]axis cs:3,5.085) {33$\times$};
\node[font=\scriptsize, rotate=90, anchor=west, inner sep=1pt] at ([xshift=-5.80pt]axis cs:4,1.44) {10$\times$};
\end{axis}
\end{tikzpicture}
\caption{Exact join on five datasets, per-row top-10---\normalfont{We label the speedup of Sirius over Faiss-CPU on each dataset. The hollow bars for DuckDB are estimated runtime due to timeout.}}
\label{fig:exact}
\end{figure}

%% file: figs-eval/fig_scale.tex
\begin{figure}[t]
\centering
\begin{tikzpicture}
\begin{axis}[vjlegend, legend columns=3, legend style={font=\footnotesize, /tikz/every even column/.append style={column sep=5pt}}]
\addplot[draw=none, forget plot] coordinates {(0,0) (1,1)};
\addlegendimage{color=cApprox, mark=diamond*, mark options={solid, mark size=1.8pt}, line width=0.8pt}\addlegendentry{Sirius}
\addlegendimage{color=cFaiss!45!white, mark=pentagon*, mark options={solid, mark size=1.5pt}, line width=0.8pt}\addlegendentry{Faiss-CPU}
\addlegendimage{color=cDuck, mark=triangle*, mark options={solid, mark size=1.6pt}, line width=0.8pt}\addlegendentry{DuckDB}
\end{axis}
\end{tikzpicture}\\[-1pt]
\begin{tikzpicture}
\begin{axis}[vj, xmode=log, ymode=log, scale only axis, width=0.38\columnwidth, height=2.3cm, log ticks with fixed point, xlabel style={yshift=3pt}, tick label style={font=\scriptsize}, label style={font=\footnotesize}, every axis plot/.append style={line width=0.8pt}, clip=false, xmin=700000, xmax=1.45e+07, xtick={1000000,3000000,10000000}, xticklabels={1M,3M,10M}, ymin=0.15, ymax=20000, ytick={1,100,10000}, yticklabels={1,100,10\,000}, xlabel={(a) build rows}, ylabel={Runtime (s)}, ylabel style={yshift=-4pt}]
\fill[cPQ, fill opacity=0.13] (axis cs:5.5e+06,0.15) rectangle (rel axis cs:1,1);
\node[font=\scriptsize, text=black!60, anchor=south, inner sep=1pt] at (axis cs:9.0e+06,0.17) {host};
\addplot[color=cDuck, mark=triangle*, mark options={solid, mark size=1.6pt}] coordinates {(1000000,712.7)};
\addplot[color=cDuck, densely dotted, no marks, forget plot] coordinates {(1000000,712.7) (3000000,2069) (10000000,6898)};
\addplot[color=cDuck, only marks, mark=triangle*, mark options={solid, fill=white, line width=0.35pt}, mark size=1.9pt, forget plot] coordinates {(3000000,2069) (10000000,6898)};
\addplot[color=cFaiss!45!white, mark=pentagon*, mark options={solid, mark size=1.5pt}] coordinates {(1000000,20.55) (3000000,57.8) (10000000,170.2)};
\addplot[color=cApprox, mark=diamond*, mark options={solid, mark size=1.8pt}] coordinates {(1000000,0.297) (3000000,0.846) (10000000,5.085)};
\end{axis}
\end{tikzpicture}\hfill
\begin{tikzpicture}
\begin{axis}[vj, xmode=log, ymode=log, scale only axis, width=0.38\columnwidth, height=2.3cm, log ticks with fixed point, xlabel style={yshift=3pt}, tick label style={font=\scriptsize}, label style={font=\footnotesize}, every axis plot/.append style={line width=0.8pt}, clip=false, xmin=0.55, xmax=1800, xtick={1,10,100,1000}, xticklabels={1,10,100,1k}, ymin=0.15, ymax=3000, ytick={1,30,1000}, yticklabels={1,30,1\,000}, xlabel={(b) $k$}]
\addplot[color=cDuck, mark=triangle*, mark options={solid, mark size=1.6pt}] coordinates {(1,714.9) (10,712.7) (100,721.4) (1000,731.0)};
\addplot[color=cFaiss!45!white, mark=pentagon*, mark options={solid, mark size=1.5pt}] coordinates {(1,16.28) (10,20.55) (100,21.12) (1000,19.87)};
\addplot[color=cApprox, mark=diamond*, mark options={solid, mark size=1.8pt}] coordinates {(1,0.287) (10,0.297) (100,0.358) (1000,0.716)};
\end{axis}
\end{tikzpicture}
\caption{Exact join as the build table size and $k$ grow---\normalfont{On the MS MARCO dataset (a) Sweeping build table size with 10k probe rows. Shaded area: build table is larger than GPU memory (b) Sweeping $k$ (1M build rows and 10k probe rows). DuckDB at 3M and 10M build rows is projected from a sample of the probe rows.}}
\label{fig:scale}
\end{figure}
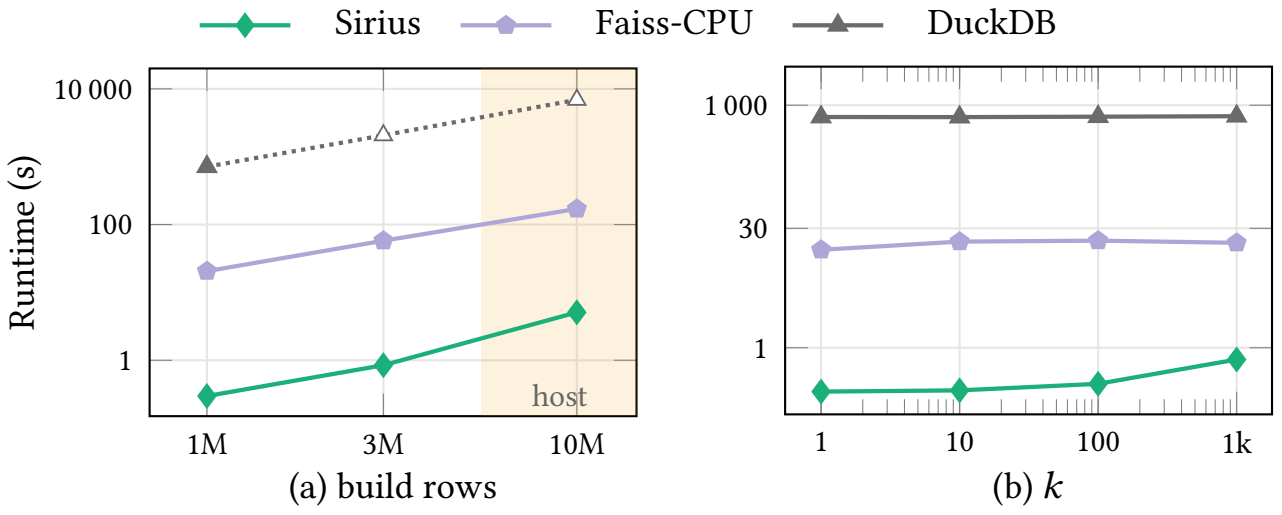

%% file: figs-eval/fig_buildsearch.tex
\begin{figure}
\providecolor{cRaBitQ}{HTML}{C2185B}%
\centering
\begin{tikzpicture}
\begin{axis}[vj, ymode=log, log origin y=infty, scale only axis, width=0.82\columnwidth, height=2.9cm, ymin=0.01, ymax=10000, ytick={0.01,0.1,1,10,100,1000,10000}, yticklabels={0.01,0.1,1,10,100,1\,000,10\,000}, ylabel={Runtime (s)}, ymajorgrids=true, xmajorgrids=false, xtick style={draw=none}, xmin=0, xmax=2, xtick={0,1,2}, enlarge x limits=0.26, clip=false, xticklabels={{10k probe rows},{1M probe rows},{10M probe rows}}, xticklabel style={font=\footnotesize}, tick label style={font=\footnotesize}, legend columns=3, legend cell align=left, legend style={font=\footnotesize, draw=none, fill=none, at={(0.5,1.03)}, anchor=south, /tikz/every even column/.append style={column sep=3pt}}, legend image code/.code={\draw[draw=none, #1] (0cm,-0.08cm) rectangle (0.22cm,0.12cm);}]
\addlegendimage{fill=cApprox}\addlegendentry{Partitioned join}
\addlegendimage{fill=cSiriusL}\addlegendentry{Exact join}
\addlegendimage{fill=cPQ}\addlegendentry{INLJ (IVF-SQ)}
\addlegendimage{fill=cDuck}\addlegendentry{INLJ (DuckDB HNSW, CPU)}
\addplot[draw=none, forget plot] coordinates {(0,1) (1,1) (2,1)};
\fill[fill=cApprox] ([xshift=-13.20pt]axis cs:0,0.01) rectangle ([xshift=-7.20pt]axis cs:0,3.57);
\fill[fill=cApprox] ([xshift=-13.20pt]axis cs:1,0.01) rectangle ([xshift=-7.20pt]axis cs:1,13.68);
\fill[fill=cApprox] ([xshift=-13.20pt]axis cs:2,0.01) rectangle ([xshift=-7.20pt]axis cs:2,62.95);
\fill[fill=cSiriusL] ([xshift=-6.40pt]axis cs:0,0.01) rectangle ([xshift=-0.40pt]axis cs:0,5.06);
\fill[fill=cSiriusL] ([xshift=-6.40pt]axis cs:1,0.01) rectangle ([xshift=-0.40pt]axis cs:1,193.35);
\fill[fill=cSiriusL] ([xshift=-6.40pt]axis cs:2,0.01) rectangle ([xshift=-0.40pt]axis cs:2,1790.2);
\fill[fill=cDuck] ([xshift=7.20pt]axis cs:0,0.01) rectangle ([xshift=13.20pt]axis cs:0,634.95);
\fill[fill=white, draw=cDuck, line width=0.5pt] ([xshift=7.20pt]axis cs:1,0.01) rectangle ([xshift=13.20pt]axis cs:1,1397.1);
\fill[fill=white, draw=cDuck, line width=0.5pt] ([xshift=7.20pt]axis cs:2,0.01) rectangle ([xshift=13.20pt]axis cs:2,8327.1);
\draw[black, line width=1.1pt] ([xshift=-13.50pt]axis cs:0,0.272) -- ([xshift=-6.90pt]axis cs:0,0.272);
\draw[black, line width=1.1pt] ([xshift=-13.50pt]axis cs:1,8.9) -- ([xshift=-6.90pt]axis cs:1,8.9);
\draw[black, line width=1.1pt] ([xshift=-13.50pt]axis cs:2,56.32) -- ([xshift=-6.90pt]axis cs:2,56.32);
\draw[black, line width=1.1pt] ([xshift=-6.70pt]axis cs:0,1.9) -- ([xshift=-0.10pt]axis cs:0,1.9);
\draw[black, line width=1.1pt] ([xshift=-6.70pt]axis cs:1,190.19) -- ([xshift=-0.10pt]axis cs:1,190.19);
\draw[black, line width=1.1pt] ([xshift=-6.70pt]axis cs:2,1787) -- ([xshift=-0.10pt]axis cs:2,1787);
\draw[black, line width=1.1pt] ([xshift=6.90pt]axis cs:0,7.88) -- ([xshift=13.50pt]axis cs:0,7.88);
\draw[black, line width=1.1pt] ([xshift=6.90pt]axis cs:1,770) -- ([xshift=13.50pt]axis cs:1,770);
\draw[black, line width=1.1pt] ([xshift=6.90pt]axis cs:2,7700) -- ([xshift=13.50pt]axis cs:2,7700);
\fill[fill=cPQ] ([xshift=0.40pt]axis cs:0,0.01) rectangle ([xshift=6.40pt]axis cs:0,10.73);
\draw[black, line width=1.1pt] ([xshift=0.10pt]axis cs:0,4.13) -- ([xshift=6.70pt]axis cs:0,4.13);
\fill[fill=cPQ] ([xshift=0.40pt]axis cs:1,0.01) rectangle ([xshift=6.40pt]axis cs:1,241.8);
\draw[black, line width=1.1pt] ([xshift=0.10pt]axis cs:1,140.7) -- ([xshift=6.70pt]axis cs:1,140.7);
\fill[fill=cPQ] ([xshift=0.40pt]axis cs:2,0.01) rectangle ([xshift=6.40pt]axis cs:2,797.2);
\draw[black, line width=1.1pt] ([xshift=0.10pt]axis cs:2,695.9) -- ([xshift=6.70pt]axis cs:2,695.9);
\end{axis}
\end{tikzpicture}
\caption{Approximate vector join---\normalfont{MS MARCO-10M at recall $\ge0.90$. Each bar includes the build and probe time; the black mark on a bar indicates the probe time alone. Hollow bars are projected from a smaller probe side due to timeout.}}
\label{fig:buildsearch}
\end{figure}
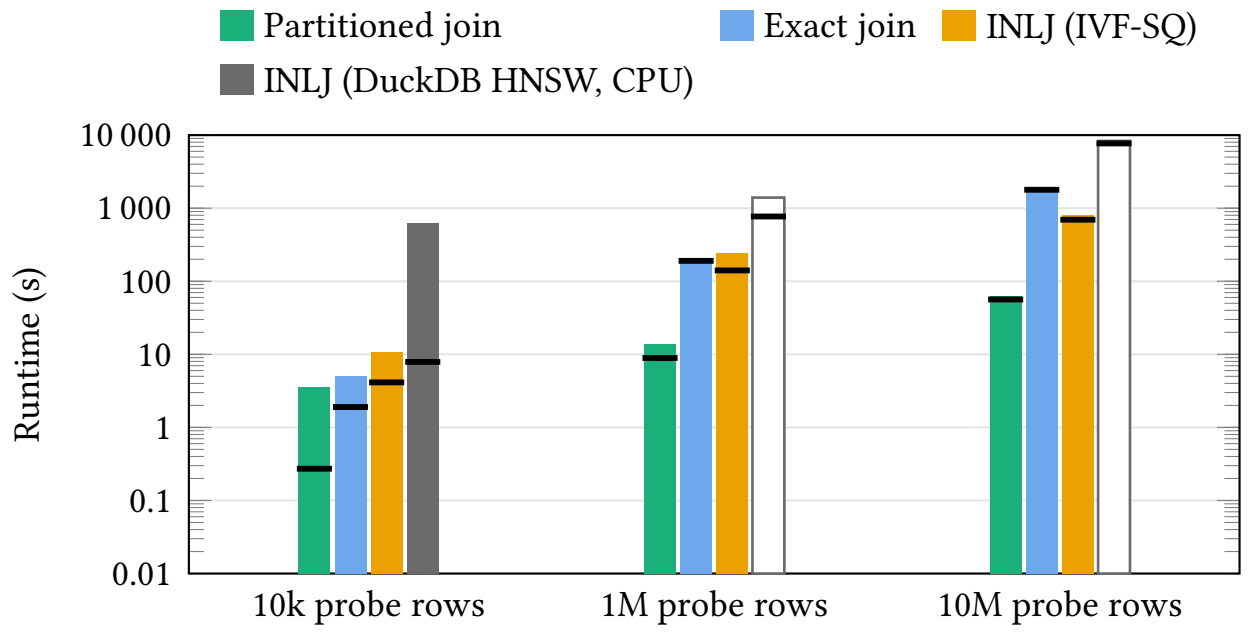

%% file: figs-eval/tab_buildjoin.tex
\begin{table}[t]
\centering\footnotesize
\setlength{\tabcolsep}{3pt}
\begin{tabular}{@{}lrrrrrr@{}}
\toprule
 & \multicolumn{2}{c}{10k probe rows} & \multicolumn{2}{c}{1M probe rows} & \multicolumn{2}{c}{10M probe rows} \\
\cmidrule(lr){2-3}\cmidrule(lr){4-5}\cmidrule(l){6-7}
Method & Build & Probe & Build & Probe & Build & Probe \\
\midrule
Partitioned join & 3.3 & 0.27 & 4.8 & 8.9 & 6.6 & 56.3 \\
Exact join & 3.2 & 1.9 & 3.2 & 190 & 3.2 & 1,787 \\
INLJ (IVF-SQ) & 6.6 & 4.1 & 101 & 141 & 101 & 696 \\
INLJ (DuckDB HNSW) & 627 & 7.9 & 627 & 770$^*$ & 627 & 7,700$^*$ \\
\bottomrule
\end{tabular}
\caption{Build and probe time (in seconds) breakdown for Figure~\ref{fig:buildsearch}---\normalfont{%
For the partitioned and exact joins, build includes the partitioning and quantizing the vectors. $^*$Projected from a smaller probe side.}}
\label{tab:buildjoin}
\end{table}

%% file: figs-eval/fig_frontier1m.tex
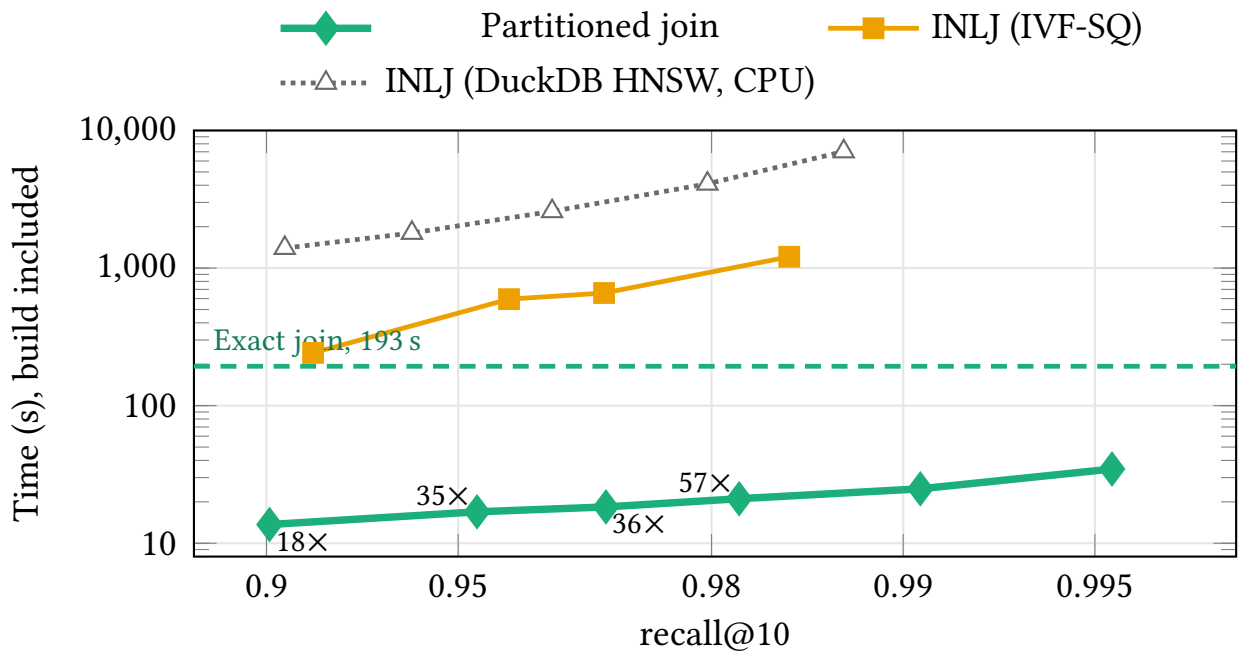
\begin{figure}[t]
\centering
\providecolor{cRaBitQ}{HTML}{C2185B}%
\pgfplotsset{sSirA/.style={color=cApprox, mark=diamond*, line width=1.4pt, mark size=2.2pt}, sFaissG/.style={color=cFaiss, mark=square, densely dashed, mark options={solid}}, sPQ/.style={color=cPQ, mark=star, mark options={solid}}, sCagra/.style={color=cCagra, mark=triangle*, mark options={solid}}, sRaBitQ/.style={color=cRaBitQ, mark=pentagon*, densely dotted, mark options={solid}}}%
\begin{tikzpicture}
\begin{axis}[vj, width=\columnwidth, height=4.4cm, xmode=log, ymode=log, x dir=reverse, xmin=0.003, xmax=0.13, xtick={0.1,0.05,0.02,0.01,0.005}, xticklabels={0.9,0.95,0.98,0.99,0.995}, log ticks with fixed point, xlabel={recall@10}, xlabel style={yshift=2pt}, ymin=8, ymax=10000, ylabel={Time (s), build included}, legend columns=2, legend style={font=\footnotesize, draw=none, fill=none, at={(0.5,1.02)}, anchor=south}]
\addplot[sSirA] coordinates {(0.0989,13.68) (0.0467,16.92) (0.0293,18.37) (0.0181,21.07) (0.0094,24.87) (0.0047,34.64)};
\addlegendentry{Partitioned join}
\addplot[sPQ, mark=square*, mark size=1.6pt] coordinates {(0.0845,241.8) (0.0416,594.6) (0.0295,658.9) (0.0151,1208.3)};
\addlegendentry{INLJ (IVF-SQ)}
\addplot[color=cDuck, densely dotted, mark=triangle*, mark options={solid, fill=white, line width=0.4pt}, mark size=2.2pt] coordinates {(0.0936,1397.1) (0.0591,1799.0) (0.0356,2584.8) (0.0203,4097.8) (0.0124,7037.6)};
\addlegendentry{INLJ (DuckDB HNSW, CPU)}
\node[font=\scriptsize, anchor=north west, inner sep=1pt] at (axis cs:0.0989,13.68) {18$\times$};
\node[font=\scriptsize, anchor=south east, inner sep=1pt] at (axis cs:0.0467,16.92) {35$\times$};
\node[font=\scriptsize, anchor=north west, inner sep=1pt] at (axis cs:0.0293,18.37) {36$\times$};
\node[font=\scriptsize, anchor=south east, inner sep=1pt] at (axis cs:0.0181,21.07) {57$\times$};
\addplot[color=cApprox, no marks, densely dashed, line width=0.9pt, forget plot] coordinates {(0.13,193.35) (0.003,193.35)};
\node[font=\scriptsize, text=cApprox!70!black, anchor=south west, inner sep=1.5pt] at (axis cs:0.125,193.35) {Exact join, 193\,s};
\end{axis}
\end{tikzpicture}
\caption{Recall vs. runtime---\normalfont{1M probe rows on MS MARCO-10M. The DuckDB numbers are projected due to timeout}}
\label{fig:frontier1m}
\end{figure}

%% file: figs-eval/fig_ooc.tex
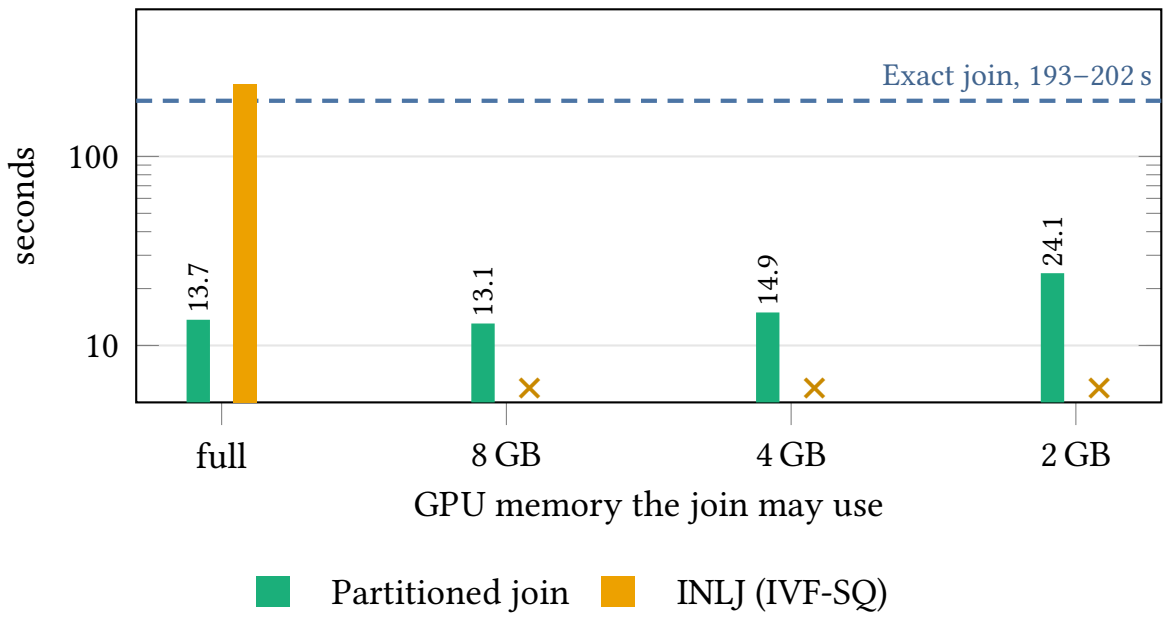
\begin{figure}[t]
\centering
\providecolor{cRaBitQ}{HTML}{C2185B}%
\pgfplotsset{vjbar/.style={draw=none}}%
\pgfplotsset{vjooc/.style={vj, ybar, ymajorgrids=true, xmajorgrids=false, xtick pos=left, enlarge x limits=0.10, tick label style={font=\footnotesize}, scale only axis, width=0.80\columnwidth, height=2.6cm, xlabel style={yshift=2pt}}}
\begin{tikzpicture}
\begin{axis}[vjooc, bar width=4.4pt, ymode=log, log origin=infty, ymin=5, ymax=600, ytick={10,100}, yticklabels={10,100}, symbolic x coords={full,c8,c4,c2}, xtick={full,c8,c4,c2}, xticklabels={full,8\,GB,4\,GB,2\,GB}, ylabel={seconds}, xlabel={GPU memory the join may use}]
\addplot[draw=none, forget plot] coordinates {(full,0) (c2,0)};
\addplot[vjbar, fill=cApprox, bar shift=-4.4pt] coordinates {(full,13.68) (c8,13.07) (c4,14.95) (c2,24.12)};
\node[font=\scriptsize, inner sep=1pt, rotate=90, anchor=west] at ([xshift=-4.4pt]axis cs:full,13.68) {13.7};
\node[font=\scriptsize, inner sep=1pt, rotate=90, anchor=west] at ([xshift=-4.4pt]axis cs:c8,13.07) {13.1};
\node[font=\scriptsize, inner sep=1pt, rotate=90, anchor=west] at ([xshift=-4.4pt]axis cs:c4,14.95) {14.9};
\node[font=\scriptsize, inner sep=1pt, rotate=90, anchor=west] at ([xshift=-4.4pt]axis cs:c2,24.12) {24.1};
\draw[cSiriusL!70!black, densely dashed, line width=0.8pt] ({rel axis cs:0,0} |- {axis cs:full,197}) -- ({rel axis cs:1,0} |- {axis cs:full,197});
\node[font=\scriptsize, text=cSiriusL!60!black, anchor=south east, inner sep=1.5pt] at ({rel axis cs:1,0} |- {axis cs:full,197}) {Exact join, 193--202\,s};
\addplot[vjbar, fill=cPQ, bar shift=4.4pt] coordinates {(full,241.8)};
\node[font=\footnotesize, text=cPQ!85!black, anchor=south, inner sep=0.5pt] at ([xshift=4.4pt]axis cs:c8,5) {$\boldsymbol{\times}$};
\node[font=\footnotesize, text=cPQ!85!black, anchor=south, inner sep=0.5pt] at ([xshift=4.4pt]axis cs:c4,5) {$\boldsymbol{\times}$};
\node[font=\footnotesize, text=cPQ!85!black, anchor=south, inner sep=0.5pt] at ([xshift=4.4pt]axis cs:c2,5) {$\boldsymbol{\times}$};
\end{axis}
\end{tikzpicture}\\[2pt]
\begin{tikzpicture}
\begin{axis}[vjlegend, legend columns=3, legend style={font=\footnotesize, /tikz/every even column/.append style={column sep=4pt}}, legend image code/.code={\draw[#1,draw=none] (0cm,-0.08cm) rectangle (0.22cm,0.12cm);}]
\addplot[draw=none, forget plot] coordinates {(0,0) (1,1)};
\addlegendimage{fill=cApprox}\addlegendentry{Partitioned join}
\addlegendimage{fill=cPQ}\addlegendentry{INLJ (IVF-SQ)}
\end{axis}
\end{tikzpicture}
\caption{Runtime with limited GPU memory on MS MARCO-10M (1M probe rows, recall $\ge$0.90)---\normalfont{Full GPU, 8 GB, 4 GB and 2 GB caps. $\times$: out of GPU memory. Dashed line: exact join.}}
\label{fig:ooc}
\end{figure}

%% file: figs-eval/fig_ablation.tex
\begin{figure}[t]
\centering
\begin{tikzpicture}
\begin{axis}[vj, xbar, width=0.78\columnwidth, height=4.6cm, bar width=6pt, xmin=0, xmax=32, xtick={0,5,10,15,20}, xlabel={Join time (s)}, y dir=reverse, ymin=-0.6, ymax=6.0, ytick={0,1,2,3,4.4,5.4}, yticklabels={{Existing top-$k$ kernel},{FP32, separate filter},{FP16, separate filter},{INT8, separate filter},{FP16, fused filter},{INT8, fused filter}}, yticklabel style={font=\footnotesize, align=right}, xmajorgrids=true, ymajorgrids=false, clip=false]
\addplot[fill=cCuvs, draw=none, bar shift=0pt] coordinates {(19.13,0)};
\node[font=\scriptsize, anchor=west, inner sep=2pt] at (axis cs:19.13,0) {19.13\,s};
\addplot[fill=cApprox, draw=none, bar shift=0pt] coordinates {(19.225,1) (3.598,2) (3.064,3) (2.661,4.4) (1.970,5.4)};
\node[font=\scriptsize, anchor=west, inner sep=2pt] at (axis cs:19.225,1) {19.23\,s, 1.0$\times$};
\node[font=\scriptsize, anchor=west, inner sep=2pt] at (axis cs:3.598,2) {3.60\,s, 5.3$\times$};
\node[font=\scriptsize, anchor=west, inner sep=2pt] at (axis cs:3.064,3) {3.06\,s, 6.2$\times$};
\node[font=\scriptsize, anchor=west, inner sep=2pt] at (axis cs:2.661,4.4) {2.66\,s, 7.2$\times$};
\node[font=\scriptsize, anchor=west, inner sep=2pt] at (axis cs:1.970,5.4) {1.97\,s, 9.7$\times$};
\draw[black!35, line width=0.4pt] (axis cs:0,3.7) -- (axis cs:32,3.7);
\end{axis}
\end{tikzpicture}\\[-1pt]
{\footnotesize (a) Quantized vectors and the fused filter}\\[4pt]
\begin{tikzpicture}
\begin{axis}[vj, xmode=log, width=\columnwidth, height=4.2cm, xmin=150, xmax=2.2e6, xtick={256,1024,4096,16384,65536,262144,1048576}, xticklabels={256,1k,4k,16k,64k,256k,never}, ymin=1.6, ymax=7.2, ytick={2,3,4,5,6,7}, xlabel={Build rows between two updates of the bound}, ylabel={join time (s)}, ylabel style={yshift=-3pt}, every axis plot/.append style={line width=0.8pt}, clip=false]
\addplot[color=cFaiss, mark=square*, mark options={solid, mark size=1.5pt}] coordinates {(256,6.206) (1024,3.535) (4096,2.905) (16384,2.936) (65536,3.093) (262144,3.729) (1048576,5.867)};
\addplot[color=cApprox, no marks, densely dashed, line width=0.9pt] coordinates {(150,2.618) (2.2e6,2.618)};
\node[font=\scriptsize, text=cApprox!70!black, anchor=north, inner sep=2.5pt] at (axis cs:16384,2.618) {Sirius: interval doubles after each update, 2.62\,s};
\node[font=\scriptsize, text=cFaiss, anchor=south, inner sep=2pt] at (axis cs:16384,4.6) {fixed interval};
\node[font=\scriptsize, text=cFaiss, anchor=south, inner sep=3pt] at (axis cs:256,6.206) {2.37$\times$};
\node[font=\scriptsize, text=cFaiss, anchor=south, inner sep=3pt] at (axis cs:1024,3.535) {1.35$\times$};
\node[font=\scriptsize, text=cFaiss, anchor=south, inner sep=3pt] at (axis cs:4096,2.905) {1.11$\times$};
\node[font=\scriptsize, text=cFaiss, anchor=south, inner sep=3pt] at (axis cs:16384,2.936) {1.12$\times$};
\node[font=\scriptsize, text=cFaiss, anchor=south, inner sep=3pt] at (axis cs:65536,3.093) {1.18$\times$};
\node[font=\scriptsize, text=cFaiss, anchor=south, inner sep=3pt] at (axis cs:262144,3.729) {1.42$\times$};
\node[font=\scriptsize, text=cFaiss, anchor=south, inner sep=3pt] at (axis cs:1048576,5.867) {2.24$\times$};
\end{axis}
\end{tikzpicture}\\[-1pt]
{\footnotesize (b) Schedule for updating the bound}
\caption{Exact join ablation study---\normalfont{Studying the effect of two optimizations (a) The existing top-$k$ kernel, then FP16 and INT8 vectors and the fused filter, with speedups over it (b) Updating the join kernel bound at a fixed vs. exponential interval.}}
\label{fig:ablation}
\end{figure}
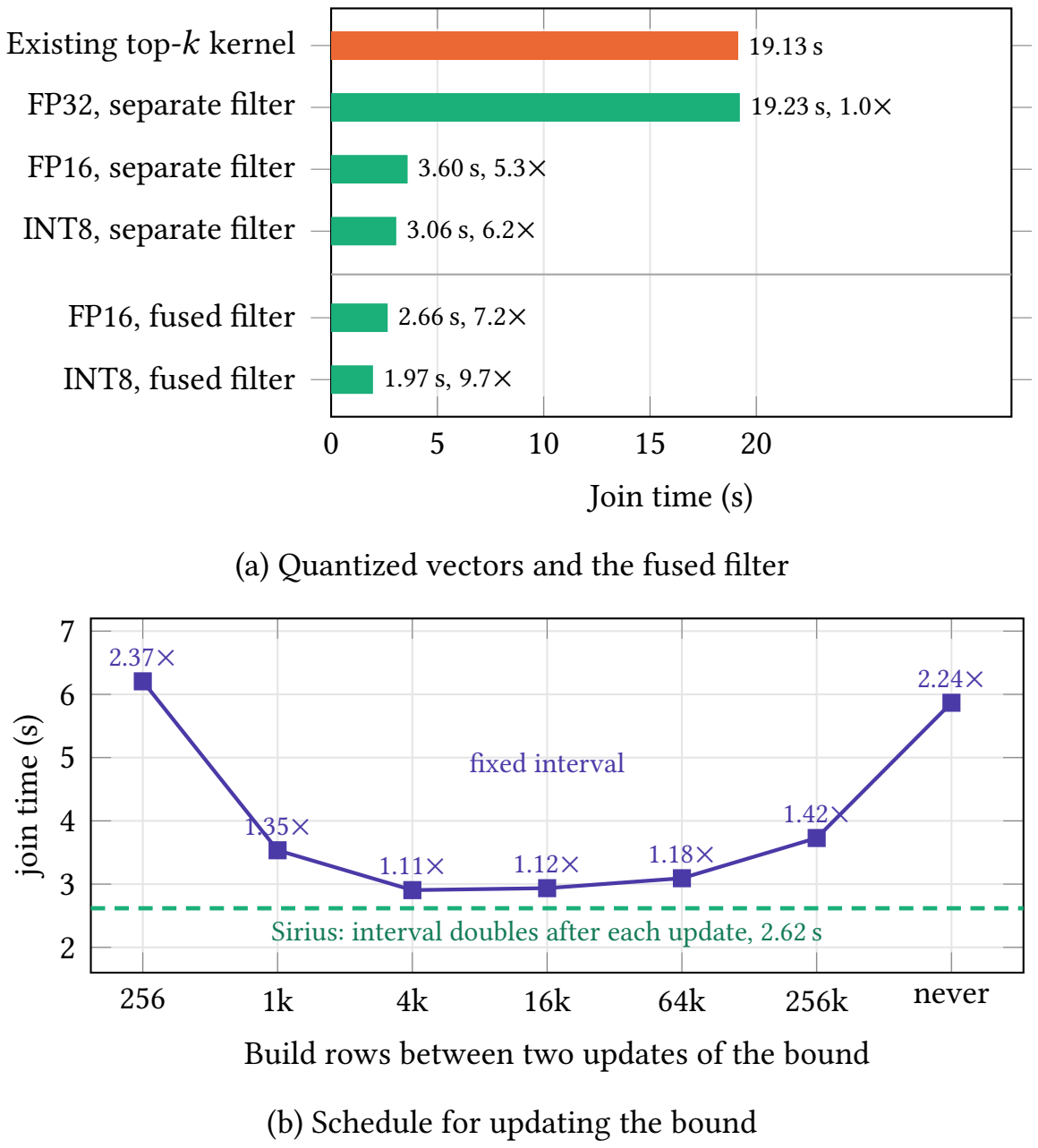

%% file: figs-eval/fig_sql.tex
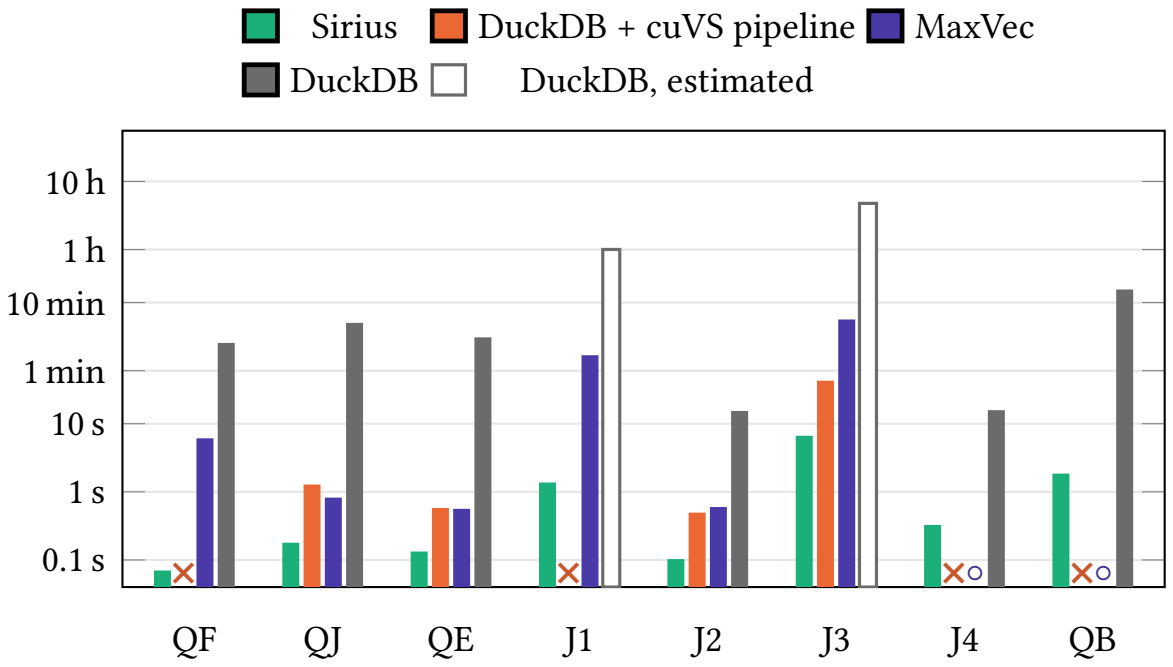
\begin{figure}[t]
\centering
\begin{tikzpicture}
\begin{axis}[vj, ybar, ymode=log, log origin y=infty, width=\columnwidth, height=4.6cm, bar width=3.2pt,
  ymin=0.04, ymax=200000, ytick={0.1,1,10,60,600,3600,36000}, yticklabels={0.1\,s,1\,s,10\,s,1\,min,10\,min,1\,h,10\,h},
  ymajorgrids=true, xmajorgrids=false, symbolic x coords={QF,QJ,QE,J1,J2,J3,J4,QB}, xtick={QF,QJ,QE,J1,J2,J3,J4,QB},
  xtick style={draw=none}, enlarge x limits=0.08, legend columns=3,
  legend style={font=\footnotesize, draw=none, fill=none, at={(0.5,1.02)}, anchor=south},
  legend image code/.code={\draw[#1] (0cm,-0.08cm) rectangle (0.22cm,0.12cm);}]
\addplot[fill=cApprox, draw=none, bar shift=-6pt] coordinates {(QF,0.070) (QJ,0.179) (QE,0.133) (J1,1.371) (J2,0.103) (J3,6.656) (J4,0.327) (QB,1.852)};
\addplot[fill=cCuvs, draw=none, bar shift=-2pt] coordinates {(QJ,1.28) (QE,0.58) (J2,0.495) (J3,42.8)};
\addplot[fill=cFaiss, draw=none, bar shift=2pt] coordinates {(QF,6.1) (QJ,0.822) (QE,0.563) (J1,101.2) (J2,0.598) (J3,338.9)};
\addplot[fill=cDuck, draw=none, bar shift=6pt] coordinates {(QF,153.4) (QJ,302.2) (QE,185.3) (J2,15.4) (J4,15.8) (QB,933.6)};
\addplot[fill=white, draw=cDuck, line width=0.6pt, bar shift=6pt] coordinates {(J1,3615) (J3,17161)};
\legend{Sirius, {DuckDB + cuVS pipeline}, MaxVec, DuckDB, {DuckDB, estimated}}
\node[font=\footnotesize, text=cCuvs!85!black, anchor=south, inner sep=0.5pt] at ([xshift=-2pt]axis cs:QF,0.04) {$\boldsymbol{\times}$};
\node[font=\footnotesize, text=cCuvs!85!black, anchor=south, inner sep=0.5pt] at ([xshift=-2pt]axis cs:J1,0.04) {$\boldsymbol{\times}$};
\node[font=\footnotesize, text=cCuvs!85!black, anchor=south, inner sep=0.5pt] at ([xshift=-2pt]axis cs:QB,0.04) {$\boldsymbol{\times}$};
\node[font=\footnotesize, text=cCuvs!85!black, anchor=south, inner sep=0.5pt] at ([xshift=-2pt]axis cs:J4,0.04) {$\boldsymbol{\times}$};
\node[font=\footnotesize, text=cFaiss!85!black, anchor=south, inner sep=0.5pt] at ([xshift=2pt]axis cs:J4,0.04) {$\circ$};
\node[font=\footnotesize, text=cFaiss!85!black, anchor=south, inner sep=0.5pt] at ([xshift=2pt]axis cs:QB,0.04) {$\circ$};
\end{axis}
\end{tikzpicture}
\caption{Vec-H Benchmark---\normalfont{MaxVec keeps its data in host memory, the others in GPU memory.}}
\label{fig:sql}
\end{figure}

%% file: sections/7-related.tex
\section{Related Work}\label{sec:related}

\begin{table}[t]
\centering\small
\setlength{\tabcolsep}{2.6pt}
\definecolor{vjgpu}{HTML}{E6F3E6}
\definecolor{siriusgreen}{HTML}{8CC68C}
\begin{tabular}{@{}llllll@{}}
\toprule
System & Modes & Answer & \shortstack[l]{Beyond\\GPU mem.} & \shortstack[l]{Self-join\\only} & SQL \\
\midrule
SimJoin~\cite{XieSimJoin25} & T, R & approx. & -- & no & no \\
Kim et al.~\cite{KimVectorJoin26} & T & approx. & -- & no & no \\
DiskJoin~\cite{ChenDiskJoin25} & T & approx. & -- & no & no \\
Faiss range search~\cite{DouzeFaiss24} & T & exact & -- & no & no \\
\texttt{EXACT NEAREST BY}~\cite{DatabricksNearestByJoinBlog26} & R & exact & -- & no & yes \\
\texttt{APPROX NEAREST BY}~\cite{DatabricksNearestByJoinBlog26} & R & approx. & -- & no & yes \\
\rowcolor{vjgpu} cuVS all-neighbors~\cite{NvidiaCuVS26,ParkUMAP26} & R & approx. & yes & yes & no \\
\rowcolor{vjgpu} cuVS $\varepsilon$-neighborhood~\cite{CuVSEpsilonNeighborhood} & T & exact & no & no & no \\
\rowcolor{vjgpu} NeMo Curator~\cite{NeMoCurator} & T & approx. & yes & yes & no \\
\rowcolor{vjgpu} MaxVec exhaustive~\cite{MaxVec26} & R & exact & yes & no & yes \\ %
\rowcolor{vjgpu} MaxVec indexed~\cite{MaxVec26} & R & approx. & yes & no & yes \\
\rowcolor{siriusgreen} Sirius exact join & R, G, T & exact & yes & no & yes \\
\rowcolor{siriusgreen} Sirius approximate join & R, G, T & approx. & yes & no & yes \\
\bottomrule
\end{tabular}
\caption{Closest prior work, one row per operator---\normalfont{R, G, T: per-row top-$k$, global top-$k$, threshold. Shaded rows run on the GPU. 
}}
\label{tab:related}
\end{table}

Each building block of the Sirius vector join has prior art: $k$-means partitioning, approximate similarity joins, and GPU distance kernels. Table~\ref{tab:related} summarizes the closest systems.
Vector join with Sirius integration can capture all use cases mentioned in the table under a simple SQL interface, with GPU acceleration.

\paragraph{Similarity joins}
SimJoin argues, similar to vector join, that a join should not run as one search per probe row, and it seeds the graph search of each probe row with the results of a similar row~\cite{XieSimJoin25}.
Kim et al.\ extend this sharing of work across probe rows with a graph built offline over both inputs~\cite{KimVectorJoin26}.
DiskJoin runs billion-scale threshold joins from SSDs and prunes pairs of buckets probabilistically~\cite{ChenDiskJoin25}.
These three systems run on the CPU, and the first two require a graph built offline; Sirius builds its partitions within the statement and joins them on the GPU.
For deduplication, SemDeDup compares embeddings only within their $k$-means cluster~\cite{AbbasSemDeDup23}, which corresponds to our threshold self-join with $n_p=1$, and SieveIVF ends a row's IVF search once several consecutive partitions yield no pair above the threshold~\cite{HuSieveIVF26}.
Sirius differs from both in joining each partition with the probe rows assigned to it in one tensor-core GEMM under the exact join's bound.

\paragraph{Vector joins in SQL engines}
The design closest to ours is Databricks \texttt{NEAREST BY}, whose CPU operator scores tiles with a blocked GEMM and admits a score only if it beats the probe row's current $k$-th nearest~\cite{DatabricksNearestByJoinBlog26}.
The Sirius exact join runs the same kind of fused filter on GPU tensor cores over 1- and 2-byte quantized vectors, and widens each threshold by the measured quantization error so that the answer remains exact.
The approximate path of \texttt{NEAREST BY} scores each cluster of a persistent IVF index against the probe rows assigned to it, whereas Sirius builds its partitions within the statement.
MaxVec adds to a CPU--GPU relational engine a vector-search operator that calls Faiss or NVIDIA cuVS~\cite{MaxVec26}; we compare with it in Section~\ref{subsec:eval-sql}.
The authors find that the GPU is not the best option when the search must move data and indexes to it; Sirius instead runs the join in its own operator over vectors that Sirius already manages, with no index moving between systems. \texttt{NEAREST BY} is also a concise SQL syntax for a per-row top-$k$ join; supporting it as a third interface of the Sirius vector join is future work.

\paragraph{GPU vector search}
Faiss \texttt{big\_batch\_search} groups a batch of queries by IVF partition, as Sirius groups probe rows by partition, but over a prebuilt index~\cite{FaissBigBatchSearch}.
flyKNNG keeps the top-$k$ inside a tensor-core GEMM~\cite{JiFlyKNNG22}, and the VA-file filters on compact approximations of the vectors before re-scoring the survivors~\cite{WeberVAFile98}; the Sirius join kernel builds on both ideas (Sections~\ref{subsec:join-kernel} and~\ref{subsec:exact-codes}).
FaSTED accepts a small accuracy loss from FP16 tensor cores~\cite{CurlessFaSTED25}, and RaBitQ's error bound holds only with high probability~\cite{GaoRaBitQ24}.
In contrast, the threshold in Sirius is deterministic, derived from measured quantization errors and a worst-case rounding term, so its exact join returns the exact answer under its numerical assumptions; only the approximate join's co-partitioning can lose pairs. As future work, more optimizations from vector search, such as product quantization and dimensionality reduction, can be incorporated into the vector join to further improve its performance.

%% file: sections/8-concl.tex
\section{Conclusion}\label{sec:conclusion}

This paper studied the vector join, which relates two columns of vectors within a SQL query, and showed that it is a workload well suited to the GPU.
We implemented it as an operator of Sirius, a GPU-native SQL engine, with per-row top-$k$, global top-$k$, and threshold modes.
We developed the abstraction of an in-GPU vector join kernel and used it as a building block to design the exact and approximate variants of vector join. 
When running complex SQL queries with vector joins, Sirius is 48--2,600$\times$ faster than DuckDB.
We believe vector join should become a first-class operator in future database systems, unifying the processing of structured and unstructured data. This will open a new space with many new research questions.

%% file: sections/11-appendix.tex
\definecolor{vjhlbg}{HTML}{D7F2D0}
\makeatletter
\newcommand{\vjhl}{\def\lst@OutputBox##1{{\fboxsep\z@\colorbox{vjhlbg}{\strut\box##1}}}}
\makeatother
\lstdefinestyle{vjapp}{
    style=vj, basicstyle=\ttfamily\footnotesize,
    frame=tb, framesep=3pt, aboveskip=8pt, belowskip=4pt,
    captionpos=b, abovecaptionskip=4pt, breaklines=true,
    morekeywords={WITH,EXISTS,BETWEEN,CASE,WHEN,THEN,ELSE,END},
    deletedelim=[is]{@}{@}, moredelim=**[is][\vjhl]{@}{@}}
\section{Vec-H Statements}\label{app:vech}

Listings~\ref{lst:vech-qf}--\ref{lst:vech-qb} give the eight statements of Section~\ref{subsec:eval-sql}, as we ran them on Sirius. DuckDB ran QF, J1 and J2 in equivalent rewritten forms, which are faster for it; the artifact repository\footnote{\url{https://github.com/ducndh/sirius/tree/vldb2027-submission/vldb2027-artifact}} lists them.
They read the Vec-H data~\cite{MaxVec26}: the TPC-H tables, \texttt{reviews\_v} (product reviews with a text embedding) and \texttt{images\_main} (part images with an image embedding). The clauses that express the vector join have been {\fboxsep=0pt\colorbox{vjhlbg}{\strut highlighted}}.

\begin{lstlisting}[style=vjapp,caption={\normalfont{QF (threshold join): 1-star reviews with at least 50 helpful votes, matched to other customers' 5-star reviews.}},label={lst:vech-qf}]
SELECT count(*) AS reviews, sum(n) AS pairs
FROM (SELECT l.rv_reviewkey, count(*) AS n
  FROM (SELECT * FROM reviews_v
        WHERE rv_rating = 1
          AND rv_helpful_vote >= 50) l
  JOIN reviews_v r
    @ON array_cosine_similarity(@
         @l.rv_embedding, r.rv_embedding) >= 0.9@
  WHERE r.rv_rating = 5
    AND l.rv_custkey <> r.rv_custkey
  GROUP BY l.rv_reviewkey);
\end{lstlisting}

\begin{lstlisting}[style=vjapp,caption={\normalfont{QJ (per-row top-5 join): the nearest reviews of each review of one brand's parts, counted by the other brands they hit.}},label={lst:vech-qj}]
SELECT p.p_brand, count(*) AS matches,
       round(avg(m.sim), 4) AS mean_sim
FROM (SELECT r.rv_reviewkey, r.rv_embedding
      FROM reviews_v r
      JOIN part p ON r.rv_partkey = p.p_partkey
      WHERE p.p_brand = 'Brand#13'
        AND p.p_container = 'SM DRUM') q,
  @LATERAL (SELECT r2.rv_partkey,@
      @array_cosine_similarity(@
        @q.rv_embedding, r2.rv_embedding) AS sim@
    FROM reviews_v r2
    @ORDER BY sim DESC LIMIT 5) m@
  JOIN part p ON m.rv_partkey = p.p_partkey
WHERE p.p_brand <> 'Brand#13'
GROUP BY p.p_brand
ORDER BY matches DESC, p.p_brand LIMIT 5;
\end{lstlisting}

\begin{lstlisting}[style=vjapp,caption={\normalfont{QE (per-row top-10 join): recommendations for low-rated reviews of one customer segment, keeping 5-star matches for parts the customer never ordered.}},label={lst:vech-qe}]
SELECT c.c_name, count(*) AS recs
FROM (SELECT r.rv_reviewkey, r.rv_embedding,
             r.rv_custkey
      FROM reviews_v r
      JOIN customer c ON r.rv_custkey = c.c_custkey
      JOIN nation n ON c.c_nationkey = n.n_nationkey
      WHERE n.n_name = 'GERMANY'
        AND c.c_mktsegment = 'AUTOMOBILE'
        AND r.rv_rating <= 2
        AND r.rv_helpful_vote >= 1) q,
  @LATERAL (SELECT r2.rv_partkey, r2.rv_custkey,@
      r2.rv_rating,
      @array_cosine_similarity(@
        @q.rv_embedding, r2.rv_embedding) AS sim@
    FROM reviews_v r2
    @ORDER BY sim DESC LIMIT 10) m@
  JOIN customer c ON c.c_custkey = q.rv_custkey
WHERE m.rv_rating = 5
  AND q.rv_custkey <> m.rv_custkey
  AND NOT EXISTS (
    SELECT 1 FROM orders o
    JOIN lineitem l ON o.o_orderkey = l.l_orderkey
    WHERE o.o_custkey = q.rv_custkey
      AND l.l_partkey = m.rv_partkey)
GROUP BY c.c_name
ORDER BY recs DESC, c.c_name LIMIT 5;
\end{lstlisting}

\begin{lstlisting}[style=vjapp,caption={\normalfont{J1 (threshold join): an image self-join over different parts.}},label={lst:vech-j1}]
SELECT count(*) AS pairs
FROM images_main a JOIN images_main b
  @ON array_cosine_similarity(@
       @a.i_embedding, b.i_embedding) >= 0.95@
WHERE a.i_partkey <> b.i_partkey;
\end{lstlisting}

\begin{lstlisting}[style=vjapp,caption={\normalfont{J2 (per-row top-1 join): from the reviews of the top-revenue suppliers' parts to the reviews of the top-balance suppliers' parts.}},label={lst:vech-j2}]
WITH rev AS (
  SELECT l_suppkey AS s,
    sum(l_extendedprice*(1-l_discount)) AS r
  FROM lineitem
  WHERE l_shipdate >= DATE '1996-01-01'
    AND l_shipdate < DATE '1996-04-01'
  GROUP BY 1 ORDER BY r DESC LIMIT 10),
bal AS (SELECT s_suppkey AS s FROM supplier
  ORDER BY s_acctbal DESC LIMIT 10),
lhs AS (SELECT rv_reviewkey, rv_embedding
  FROM reviews_v WHERE rv_partkey IN (
    SELECT ps_partkey FROM partsupp
    WHERE ps_suppkey IN (SELECT s FROM rev))),
rhs AS (SELECT rv_reviewkey, rv_embedding
  FROM reviews_v WHERE rv_partkey IN (
    SELECT ps_partkey FROM partsupp
    WHERE ps_suppkey IN (SELECT s FROM bal)))
SELECT count(*) AS matched_reviews,
  round(avg(sim), 4) AS avg_sim,
  sum(CASE WHEN sim >= 0.9 THEN 1 ELSE 0 END)
    AS near_identical
@FROM lhs, LATERAL (@
  @SELECT array_cosine_similarity(@
    @lhs.rv_embedding, rhs.rv_embedding) AS sim@
  @FROM rhs ORDER BY sim DESC LIMIT 1) t;@
\end{lstlisting}

\begin{lstlisting}[style=vjapp,caption={\normalfont{J3 (per-row top-5 join): recommendations for the reviews of one nation's customers, minus their own reviews and the parts they already ordered.}},label={lst:vech-j3}]
SELECT count(*) AS recs
FROM (SELECT rv_reviewkey, rv_embedding, rv_custkey
      FROM reviews_v WHERE rv_custkey IN (
        SELECT c_custkey FROM customer
        JOIN nation ON c_nationkey = n_nationkey
        WHERE n_name = 'GERMANY')) q,
  @LATERAL (SELECT r2.rv_partkey, r2.rv_custkey,@
      @array_cosine_similarity(@
        @q.rv_embedding, r2.rv_embedding) AS sim@
    FROM reviews_v r2
    @ORDER BY sim DESC LIMIT 5) m@
WHERE q.rv_custkey <> m.rv_custkey
  AND NOT EXISTS (
    SELECT 1 FROM orders o
    JOIN lineitem l ON o.o_orderkey = l.l_orderkey
    WHERE o.o_custkey = q.rv_custkey
      AND l.l_partkey = m.rv_partkey);
\end{lstlisting}

\begin{lstlisting}[style=vjapp,caption={\normalfont{J4 (global top-100 join): the nearest pairs over J2's two inputs, with J2's \texttt{WITH} clause.}},label={lst:vech-j4}]
WITH ... -- rev, bal, lhs, rhs as in J2
SELECT lhs.rv_reviewkey AS l, rhs.rv_reviewkey AS r,
  @array_cosine_distance(@
    @lhs.rv_embedding, rhs.rv_embedding) AS d@
@FROM lhs, rhs ORDER BY d LIMIT 100;@
\end{lstlisting}

\begin{lstlisting}[style=vjapp,caption={\normalfont{QB (threshold join): an image join for parts priced within 1\% of each other.}},label={lst:vech-qb}]
SELECT count(*) AS pairs
FROM images_main a
JOIN part pa ON a.i_partkey = pa.p_partkey
JOIN images_main b
  @ON array_cosine_similarity(@
       @a.i_embedding, b.i_embedding) >= 0.9@
JOIN part pb ON b.i_partkey = pb.p_partkey
WHERE a.i_partkey <> b.i_partkey
  AND pb.p_retailprice
      BETWEEN pa.p_retailprice * 0.99
          AND pa.p_retailprice * 1.01;
\end{lstlisting}

%% file: sections/12-appendix-proof.tex
\providecommand{\norm}[1]{\lVert #1\rVert}
\section{Exactness of the In-GPU Join}\label{sec:proof}

Section~\ref{subsec:exact-codes} states that filtering on quantized vectors never removes a pair of the answer.
This appendix explains why, for FP16 vectors and Euclidean distance.
Two things separate the distance of two quantized vectors from the distance of the two vectors: the quantized vectors are rounded copies of the vectors (Section~\ref{subsec:proof-idea}), and the GPU rounds its arithmetic (Section~\ref{subsec:proof-rounding}).
The widened threshold $L'_r$ has one term for each.
Section~\ref{subsec:proof-join} then goes from one kernel call to a whole join, Section~\ref{subsec:proof-other} covers the other precisions and metrics, and Section~\ref{subsec:proof-assumptions} states what the guarantee assumes.

Throughout, the \emph{distance} $\delta(r,s)$ is the squared distance that Sirius computes in FP32 from the two rows.
It is the value a join returns, so it defines the answer.
The \emph{quantized distance} $\delta(r',s')$ is what the GEMM computes from the two quantized vectors.
The kernel keeps a pair when its quantized distance is at most the widened threshold $L'_r$.
The claim of Section~\ref{subsec:exact-codes} is that a pair of the answer always passes this test:

\begin{lemma}\label{lem:keep}
For FP16 vectors, if $\delta(r,s)\leq L_r$, then $\delta(r',s')\leq L'_r$, where
\[
  L'_r=\Bigl(\bigl(\sqrt{L_r}+\underbrace{e_r+e}_{\text{\upshape(1) quantization}}\bigr)^2+\underbrace{\eta_r}_{\text{\upshape(2) rounding}}\Bigr)\underbrace{\bigl(1+2^{-20}\bigr)}_{\text{\upshape(3) the threshold itself}}
\]
and $\eta_r=2d\,2^{-24}N_r^2$, with $N_r=\norm{r'}+\max_{s\in S}\norm{s'}$.
\end{lemma}

The threshold adds three things to $L_r$, one for each way the quantized distance of a pair can come out larger than its distance.
(1) The quantized vectors are not the original vectors: $e_r$ and $e$ say how far a quantized vector can be from its original.
(2) The GPU rounds its arithmetic: $\eta_r$ is at least the sum of all the rounding errors that matter.
(3) Sirius computes $L'_r$ itself in FP32, with a few operations that round as well; multiplying by $1+2^{-20}$ makes sure the computed threshold is not below the formula.
Section~\ref{subsec:exact-codes} writes (3) as part of $\eta_r$.
Sections~\ref{subsec:proof-idea} and~\ref{subsec:proof-rounding} show that (1) and (2) are large enough, which proves the lemma.

\paragraph{Example}
Take vectors of unit length with 1{,}024 dimensions and a threshold of $L_r=0.5$.
(1) FP16 keeps 11 bits of each dimension, so $e_r+e\leq2\cdot2^{-11}\approx0.001$, which raises the threshold to $(\sqrt{0.5}+0.001)^2\approx0.5014$.
(2) Two unit vectors give $N_r=2$, so $\eta_r=2\cdot1{,}024\cdot2^{-24}\cdot2^2\approx0.0005$, which raises it to $0.5019$.
(3) The last factor changes the seventh digit.
The filter thus compares quantized distances with about $0.502$ instead of $0.5$: the threshold is less than half a percent wider.
A pair that passes only because of the widening costs one extra FP32 distance; how many such pairs there are depends on how many lie that close to the threshold.

\subsection{The Quantization Error}\label{subsec:proof-idea}

\begin{figure}[t]
\centering
\begin{tikzpicture}[scale=0.95]
  \draw[gray] (0,0) circle (0.55);
  \draw[gray] (4.2,0) circle (0.75);
  \node[gray] at (0,0.75) {\small $e_r$};
  \node[gray] at (4.2,0.95) {\small $e$};
  \draw (0,0) -- (4.2,0) node[midway,below] {\small $\lVert r-s\rVert$};
  \draw[dashed,red!70!black] (-0.5,0.2) -- (4.85,0.3) node[midway,above] {\small $\lVert r'-s'\rVert$};
  \fill (0,0) circle (1.4pt) node[below] {\small $r$};
  \fill (4.2,0) circle (1.4pt) node[below] {\small $s$};
  \fill[red!70!black] (-0.5,0.2) circle (1.4pt) node[left] {\small $r'$};
  \fill[red!70!black] (4.85,0.3) circle (1.4pt) node[right] {\small $s'$};
\end{tikzpicture}
\caption{A quantized vector lies within its quantization error of its vector, so two quantized vectors are at most $e_r+e$ farther apart than their vectors.}
\label{fig:proof-triangle}
\end{figure}
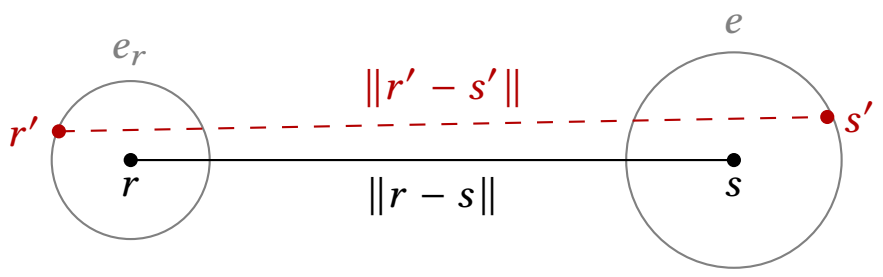

A quantized vector is a slightly moved copy of the original: $r'$ is within $e_r$ of $r$, and $s'$ is within $e$ of $s$, the largest quantization error on the build side (Figure~\ref{fig:proof-triangle}).
Moving the two ends of a pair can lengthen it by at most the two moves together, which is the triangle inequality:
\[
  \norm{r'-s'}\;\leq\;\norm{r-s}+e_r+e .
\]
A pair within the threshold has $\norm{r-s}\leq\sqrt{L_r}$, so its quantized vectors are at a squared distance of at most $(\sqrt{L_r}+e_r+e)^2$.
This is the first term of $L'_r$, and with exact arithmetic it would be the whole threshold.

\subsection{The Rounding of the GPU}\label{subsec:proof-rounding}

The GPU rounds the result of every FP32 operation, so three numbers in the argument above are slightly off:
\begin{itemize}\setlength{\itemsep}{1pt}
\item the quantized distance, which the GEMM computes with $d$ additions per pair;
\item the distance $\delta(r,s)$ itself: the answer is defined by a value that Sirius computes in FP32, not by the exact $\norm{r-s}^2$;
\item the quantization errors $e_r$ and $e$, which Sirius also computes in FP32 when it builds the quantized vectors.
\end{itemize}
The term $\eta_r$ is a budget that covers these errors together.

\paragraph{Why $\eta_r$ depends on the norms}
One FP32 operation is off by at most $u=2^{-24}$ of its result.
A sum of $d$ products, such as the dot product $r'\cdot s'$ inside the GEMM, is off by at most about $d\,u$ times the size of its terms~\cite{Higham02}, and the terms of $r'\cdot s'$ are as large as the two norms multiplied, however close $r'$ and $s'$ are.
A rounding error is therefore measured against the norms of the vectors, not against their distance.
With the largest norms a pair of $r$ can have, $N_r=\norm{r'}+\max_{s\in S}\norm{s'}$, the textbook bound on the rounding error of a quantized distance is $d\,u\,N_r^2$.

\paragraph{Why twice the textbook bound}
The textbook bound assumes that every addition rounds to the nearest FP32 value, and it covers only the GEMM.
Two things go beyond it.
First, tensor cores do not round to nearest: they truncate their partial sums, and under the model that Fasi et al.\ measured~\cite{FasiTensorCores21} the error of the GEMM is at most $1.25\,d\,u\,N_r^2$.
Second, the other rounded numbers add their own errors: the distance $\delta(r,s)$, the quantization errors, and the norms inside the quantized distance.
These are computed on the GPU's ordinary cores, which sum a row in 32 parallel chains, so a term passes through about $d/32$ additions instead of $d$; by the standard analysis of such sums~\cite{Higham02}, together they add at most $(0.1\,d+8.4)\,u\,N_r^2$ beyond what (3) already absorbs.
Sirius therefore sets the budget to twice the textbook bound, $\eta_r=2d\,u\,N_r^2$,
which is above the sum of the two, $(1.35\,d+8.4)\,u\,N_r^2$, whenever $d\geq13$; FP16 vectors exist only for widths that are multiples of 16, so the budget is enough for all of them.

This completes the argument for Lemma~\ref{lem:keep}.
With exact values, the quantized vectors of a pair of the answer are at a squared distance of at most $(\sqrt{L_r}+e_r+e)^2$ (Section~\ref{subsec:proof-idea}), and the values that the GPU computes differ from the exact ones by less than $\eta_r$ in total.

\subsection{From One Kernel Call to the Join}\label{subsec:proof-join}

Lemma~\ref{lem:keep} is about one kernel call.
A join makes many calls, and Theorem~\ref{thm:exact} states what follows for each mode; the paragraphs after it give the reason for each.

\begin{theorem}\label{thm:exact}
Under the assumptions of Section~\ref{subsec:proof-assumptions}, a threshold join returns exactly the pairs with $\delta(r,s)\leq L_r$; a per-row top-$k$ join returns, for every probe row, $k$ build rows with the $k$ smallest $\delta(r,s)$; and a global top-$k$ join returns the $k$ pairs with the smallest $\delta(r,s)$.
Ties at the $k$-th distance are broken arbitrarily.
\end{theorem}

\paragraph{Threshold join}
A threshold join passes the same $L_r$ to every kernel call, so Lemma~\ref{lem:keep} applies directly: no pair of the answer is filtered out.
The filter may keep pairs outside the answer, so Sirius computes $\delta(r,s)$ for every pair that passes and returns only those within $L_r$.
(When the query does not return distances, Sirius skips this computation for a pair whose quantized distance is below $L_r$ by the same widening, which proves the pair is in the answer.)

\paragraph{Per-row top-$k$ join}
A top-$k$ join lowers $L_r$ between kernel calls as it finds closer pairs (Section~\ref{subsec:exact-bound}).
This is safe as long as $L_r$ never falls below the true $k$-th smallest distance of $r$, because then Lemma~\ref{lem:keep} still protects the $k$ nearest pairs.
Sirius lowers $L_r$ only to a value that $k$ pairs of $r$ are known to be within; if $k$ pairs are within $L_r$, the $k$-th nearest pair is too.
A pair is known to be within a value in one of two ways.
Either its distance has been computed, or only its quantized distance $c$ is known, and then the argument of Lemma~\ref{lem:keep} read in the other direction bounds its distance:
\[
  \delta(r,s)\;\leq\;\bigl(\sqrt{c+\eta_r}+e_r+e\bigr)^2\bigl(1+2^{-20}\bigr).
\]
The $k$ nearest pairs of $r$ therefore pass every filter, and the final selection keeps the $k$ smallest computed distances.
(If the kernel's output buffer overflows, the call is run again, so no pair is lost there.)

\paragraph{Global top-$k$ join}
Each of the $k$ nearest pairs overall is among the $k$ nearest of its probe row, so a global top-$k$ join is a per-row top-$k$ join followed by one more selection.

\smallskip
The approximate join of Section~\ref{sec:approx-join} runs the same kernel on each partition, so it returns, for every probe row, the exact top $k$ among the build rows of the partitions it visits.
Its only approximation is which partitions it visits.

\subsection{Other Precisions and Metrics}\label{subsec:proof-other}

The other cases keep both parts of the argument, the quantization error and the rounding budget; only the terms change.

\paragraph{INT8 vectors}
An INT8 vector stores each dimension as a whole number of steps of one size $\sigma$, after a rotation of the vector.
The GEMM multiplies and adds these integers, which is exact, so the rounding budget $\eta_r$ disappears.
Its result counts squared steps, so the threshold is converted to the same unit: $L'_r=(\sqrt{L_r}+e_r+e)^2/\sigma^2$, times $1+2^{-20}$ as before.
The one new rounding is in the rotation, which is computed in FP32; Sirius adds a bound on it to each recorded quantization error.

\paragraph{Inner product}
An inner product is not a length, so there is no triangle inequality, but the same idea works on the product directly.
Replacing one vector at a time,
\[
  r'\cdot s'-r\cdot s=r'\cdot(s'-s)+(r'-r)\cdot s ,
\]
and each term is at most a norm times a quantization error, so $|r'\cdot s'-r\cdot s|\leq\norm{r'}\,e+e_r\,\norm{s}$.
The threshold is widened by this amount, plus a rounding budget of the same form as $\eta_r$.

\paragraph{Cosine}
For vectors of unit length, $\norm{r-s}^2=2-2\cos(r,s)$, so a cosine join is a Euclidean join over the normalized rows.
Sirius normalizes every row in FP32 and runs that join; $\delta$ is defined on the normalized rows.

\subsection{Assumptions and Scope}\label{subsec:proof-assumptions}

\paragraph{Arithmetic}
The guarantee assumes that FP32 operations on the GPU's ordinary cores follow IEEE~754 and round to nearest, which NVIDIA documents, and that the tensor cores follow the model of Fasi et al.~\cite{FasiTensorCores21}, which NVIDIA does not document: products of FP16 values are exact, and they are added in blocks of at least four with truncation.
Fasi et al.\ measured this on three other GPUs.
We probed the A5000 in the same way, both the tensor-core instruction of our kernel and the cuBLAS FP16 GEMM.
Both fit the model with blocks of eight, for a constant of 1.125 in place of the 1.25 of Section~\ref{subsec:proof-rounding}, and the largest error we observed over random and adversarial inputs corresponds to a constant of 0.18.
The guarantee therefore rests on a measured model of the hardware, and another GPU needs its own probe before it is claimed there.
The budget leaves room for a GPU that is somewhat worse: Lemma~\ref{lem:keep} holds for any constant up to 1.4.

\paragraph{Inputs}
The bounds hold when FP32 neither overflows nor underflows on the way.
Sirius checks the conditions that ensure this:
every dimension is finite;
every row norm is below 65{,}504, FP16's largest value;
no nonzero dimension of a quantized row is below $2^{-63}$ in magnitude;
not every build row is within $\sqrt d\,2^{-14}$ of the origin;
and for cosine, no row is zero.
Where a check fails, Sirius uses the FP32 kernel or refuses the quantized vectors; a zero row in a cosine join is an error.

\paragraph{Limitations}
Two paths of Sirius are outside the guarantee, and the evaluation uses neither.
First, when the build side is larger than host memory, the approximate join builds the quantized vectors while it scans the rows and skips the last two input checks, so the guarantee does not extend to inputs with extremely small values there.
Second, an approximate join over partitions that the user chose to store in FP32 returns the GEMM's values as distances, without computing $\delta(r,s)$.